\documentclass[reprint,amsmath,amssymb,aps]{revtex4-2}

\usepackage{graphicx}
\usepackage{dcolumn}
\usepackage{bm}

\newcommand{\ket}[1]{\left|#1\right\rangle}
\newcommand{\bra}[1]{\left\langle#1\right|}
\newcommand{\ketbra}[2]{\left|#1\right\rangle\!\left\langle#2\right|}

\newcommand{\adag}{\hat a^{\dagger}}
\newcommand{\ah}{\hat a}
\newcommand{\OR}{\Omega_{R}}
\newcommand{\sig}[1]{\hat\sigma_{#1}}
\newcommand{\tsig}[1]{\hat{\tilde\sigma}_{#1}}

\begin{document}

\title{All-Microwave CZ Gate for Dual-Rail Cavity Qubits via a Rabi-Driven Transmon}

\author{Natan~Karaev}
\email{natan.karaev@campus.technion.ac.il}
\affiliation{Department of Physics, Technion -- Israel Institute of Technology, Haifa 3200003, Israel}
\author{Guy Shemesh-Fried}
\affiliation{Department of Physics, Technion -- Israel Institute of Technology, Haifa 3200003, Israel}
\author{Naman Shhade}
\affiliation{Department of Physics, Technion -- Israel Institute of Technology, Haifa 3200003, Israel}
\author{Shay Hacohen-Gourgy}
\affiliation{Department of Physics, Technion -- Israel Institute of Technology, Haifa 3200003, Israel}

\begin{abstract}
Dual-rail qubits encoded in superconducting cavities combine long lifetimes with photon loss that is detected as an erasure, an error that quantum error correction tolerates well. Entangling them requires a nonlinear element between the cavities. Here we experimentally demonstrate, between two cavity modes, a controlled-Z gate in which this element is a single fixed-frequency transmon, with no flux loop, and every interaction is activated by microwave drives. With a model validated by the experiment, we predict undetected errors at the $10^{-4}$ level on hardware with typical coherence. A continuous Rabi drive dresses the transmon, and displacing a cavity converts their static dispersive coupling into a switchable exchange of excitations. A composite sequence of such exchanges imprints the conditional phase while returning every state to itself. We implement the gate on an existing device with a $25~\mu\mathrm{s}$ transmon lifetime, whose weak coupling stretches the gate to a quarter of that lifetime. Even so, we measure a conditional phase of $0.96\pi$ and a decoherence-limited process fidelity of $0.73$, close to the $0.78$ our model predicts from the measured device parameters. For dual-rail hardware with a $150~\mu\mathrm{s}$ transmon and $2~\mathrm{ms}$ cavities, the same model gives a sub-microsecond gate with a total error of $0.36\%$, of which $88\%$ is detected as erasures, leaving an undetected error of only $4 \times 10^{-4}$. On the hardware of a demonstrated flux-pumped dual-rail gate, the simulated gate reaches a comparable erasure rate and residual error.
\end{abstract}

\maketitle

\section{Introduction}
The dual-rail encoding originates in optical quantum computing, where a single
photon is shared between two paths or polarization
modes~\cite{Chuang1995,Knill2001,Kok2007}. The logical $\ket{0}_L$ and
$\ket{1}_L$ states are defined as the $\ket{01}$ and $\ket{10}$ states of the
two modes, respectively. One advantage of such an encoding is that photon
loss, its dominant error, takes the state to $\ket{00}$, out of the code
space, in an easily detectable manner. The loss is thus converted into an
erasure, an error at a known location, which error-correcting codes can
tolerate at much higher rates than errors at unknown
locations~\cite{Stace2009,Wu2022,Kubica2023}.

In superconducting circuits, dual-rail qubits have been proposed and realized both with
pairs of transmons~\cite{Kubica2023,Levine2024} and with pairs of microwave
cavities, supplemented by ancilla transmons for control and
readout~\cite{Teoh2023,Chou2024,deGraaf2025}. Transmon-based dual rails
benefit from the fast and tunable couplings developed for transmon
processors, but their erasure rate is limited by the transmon lifetimes.
Cavity-based dual rails offer millisecond
lifetimes~\cite{Reagor2016,Ganjam2024,Milul2023}, and erasure-detected cavity
dual-rail qubits have reached error rates set by the cavities and not by their
ancilla transmons~\cite{Chou2024,deGraaf2025}. However, since
the cavities are linear, entangling two cavity dual-rail qubits requires a
nonlinear element in the excitation path.

Such operations have been realized with parametric beam-splitter
interactions, through four-wave mixing in a transmon~\cite{Gao2019}, where
strong pumps induce parasitic terms, or through pumped couplers such as a flux-biased
SNAIL~\cite{Chapman2023} or a differentially driven DC-SQUID~\cite{Lu2023},
which add dedicated coupler elements and their control lines. Recently, a swap--wait--swap CZ gate through a flux-pumped
SQUID-transmon coupler was demonstrated between dual-rail cavity
qubits~\cite{Mehta2026}. A controlled-phase gate between single photons in two cavities was also demonstrated with a microwave pump on
a SQUID coupler, through a Raman-assisted cross-Kerr interaction in which the coupler is only
virtually excited~\cite{Copetudo2026}.

Here we present a CZ gate between two dual-rail cavity qubits that uses a
fixed-frequency transmon and microwave drives alone, without flux control or parametric pumping. A fixed-frequency transmon has no flux line, is insensitive to flux noise, and needs no pump, so that each additional gate adds only microwave drive lines of the kind the cavities already require. The transmon is dispersively coupled to one cavity
of each qubit and Rabi driven throughout the gate. Displacing a cavity then
converts the static dispersive shift into an exchange interaction between the
cavity and the Rabi-driven transmon~\cite{Murch2012,hacohen2016quantum,eddins2018stroboscopic,karaev2026analytical},
which we turn on and off through the frequency of the cavity drive. This
allows us to pass the control photon into the transmon, exchange it with the
target cavity and back, and return it to the control, while acquiring a
conditional phase. The exchange itself, and a SWAP between two cavity modes
based on it, were demonstrated in Ref.~\cite{karaev2026analytical}; here we use
it to build a conditional phase. We implement the gate between two cavity modes of an existing device, and
measure a process fidelity of $0.730\pm0.005$, compared to $0.778$
predicted by our model of that device, and a conditional phase of $0.96\pi$. Simulating the gate on dual-rail hardware with the same model, we find a
complete error of $3.55\times10^{-3}$ in $667$~ns at typical coherence times,
of which $87.6\%$ is heralded as erasures. The error includes the filling and
emptying of the cavities, which add $64$~ns. On the hardware of
Ref.~\cite{Mehta2026}, the simulated gate reaches a comparable erasure rate and residual
error.

This work presents the theory of the gate (Sec.~\ref{sec:theory}), its
simulation and operating point (Secs.~\ref{sec:errors}
and~\ref{sec:operating}), an experimental demonstration
(Sec.~\ref{sec:experiment}), alternative operating points
(Sec.~\ref{sec:alternative}), a comparison with existing methods
(Sec.~\ref{sec:comparison}), and a calibration procedure for experimental
systems (Appendix~\ref{app:calib}).

\section{Theory}\label{sec:theory}

\subsection{Excitation Exchange Hamiltonian}

Let us describe a transmon~\cite{Koch2007} with dispersive shift $\chi$ coupled to a single bosonic mode $\ah$~\cite{Schuster2007}, using the conventions of Ref.~\cite{Blais2021}. Rabi driving the qubit for some Rabi frequency $\OR$ and applying a drive $\epsilon(t)$ on the bosonic mode, the drive frame Hamiltonian is

\begin{equation}
  \hat H = \chi\,\sig{z}\adag\ah
         + \frac{\OR}{2}\,\sig{x}
         + \left[\epsilon(t)\,\adag + \mathrm{h.c.}\right]
         + \frac{\delta_{\rm ss}(t)}{2}\,\sig{z},
\label{eq:H_lab}
\end{equation}

where $\delta_{\rm{ss}}$ is a transmon Stark shift correction term.

We define the cavity photonic occupations as
\begin{equation}
  \alpha(t) = \bar\alpha\, e^{-iWt},
\label{eq:alpha}
\end{equation}
with $W$ the tone's detuning from the mode.
Displacing $\ah\to\ah+\alpha(t)$ and choosing
\begin{equation}  \delta_{\rm ss}(t) = -2\chi\,|\alpha(t)|^{2}
\label{eq:stark}
\end{equation}
cancels the ac-Stark shift. If we take $W=-\OR$, in the interaction picture relative to $(\OR/2)\sig{x}$,
$\sig{z}\to\tsig{+}e^{i\OR t}+\tsig{-}e^{-i\OR t}$ with $\tsig{+}=\ketbra{+}{-}$.
Keeping the non-rotating terms, we get the effective Hamiltonian 
\begin{equation}
  \hat H_{\rm eff} = g\left(\ah\,\tsig{+} + \adag\,\tsig{-}\right),
\label{eq:Heff}
\end{equation}

with $g \equiv |\chi|\,\bar\alpha$. This is a
  Jaynes--Cummings exchange between the cavity and the dressed transmon, where for each $n$ there exists an exchange interaction manifold

\begin{equation}
  \mathcal{M}_n = \left\{\ket{n,-},\;\ket{n-1,+}\right\},
\label{eq:manifolds}
\end{equation}

where $\ket{0,-}$ is the interaction dark state. In each manifold $\mathcal{M}_n$ the exchange rate is $g_n\equiv g\sqrt{n}$ [Fig.~\ref{fig:1}(a)]. Starting from $\ket{n,-}$, each manifold evolves as

\begin{equation}
  \ket{\psi(t)} = \cos{g_n t}\ket{n,-}-i\sin{g_n t}\ket{n-1,+},
\label{eq:evolution}
\end{equation}

which means that for a full period of excitation rotation, the original state acquires a phase of $\pi$. The acquired phase during the evolution of the Hamiltonian is the basis of the conditional phase. 

This evolution is valid under
\begin{equation}
  g\ll\OR\ll|\alpha_{\rm anh}|,
\label{eq:validity}
\end{equation}

where $\alpha_{\rm anh}$ is the anharmonicity of the transmon.
\subsection{Detuned Drive Hamiltonian}

Let us now consider a drive tone detuned by $\Delta$. For a tone at frequency $W=-\OR+\Delta$, we can transform the Hamiltonian with $\hat U=\exp(i\Delta t\,\adag\ah)$ to get
\begin{equation}
  \hat H_{\rm det} = -\Delta\,\adag\ah
    + g\left(\ah\tsig{+}+\adag\tsig{-}\right),
\label{eq:Hdet}
\end{equation}

so for $\mathcal{M}_n$ the splitting is $\Delta$, the coupling is $g_n$,
the mean energy $-\Delta(n-\tfrac12)$, and the generalized exchange frequency
\begin{equation}
  \Omega_n = \sqrt{\Delta^{2}+4g_n^{2}} .
\label{eq:Omegan}
\end{equation}

The detuning tilts
  the rotation axis of each manifold on its Bloch sphere, so that $\Delta$, together
  with the segment duration, steers the path each manifold takes. 

\subsection{Gate Logic}
\subsubsection{Basic Structure}

We have thus far described the evolution of a single transmon and a single harmonic mode. In order to generally describe a conditional phase gate, we need to describe a more complicated system. In a dual-rail architecture, pairs of harmonic modes represent the logical modes as $\ket{0}_L\equiv\ket{01}$ and $\ket{1}_L\equiv\ket{10}$. In our setup we will have two pairs of harmonic modes, representing two logical dual-rail qubits, and a transmon dispersively coupled to one mode in each pair. Due to the nature of the dual-rail encoding, the state of a single harmonic mode in a pair corresponds to the state of the whole pair, and thus we will currently discuss for the gate a simplified system of one harmonic mode from the control dual-rail qubit, one harmonic mode from the target dual-rail qubit, and a transmon dispersively coupled to both. This system is described by the Hamiltonian

\begin{equation}
\begin{split}  \hat H = {}& \sig{z}\sum_{r=c,t}\chi_r \adag_r\ah_r
             + \frac{\OR}{2}\sig{x}\\
           & + \sum_{r=c,t} g_r\left[e^{i(W_r t+\varphi_r)}\ah_r
             + \mathrm{h.c.}\right]\sig{z}
\end{split}
\label{eq:Hcontrol}
\end{equation}
in the displaced frame with the Stark shift cancelled, where the subscripts $c$ and $t$ refer to the control and target modes, and $\varphi_r$ is a controllable phase of the cavity drive of mode $r$.

In its simplest form [Fig.~\ref{fig:1}(a,b)], the gate consists of three steps, using the Hamiltonian in Eq.~\eqref{eq:Hcontrol}. The first step is a SWAP, performed by coupling the control to the transmon for a time $t=\pi/2g$. Thus, if there is an excitation in the control mode it excites the transmon to the higher energy dressed state. The second step, which we call the excitation rotation, passes this excitation to the target mode and back. The third step is the application of the first step again, to pass the excitation (if it exists) back to the control mode. In this described process no single basis state is converted into another, thus the evolution operator is a diagonal matrix $\mathrm{diag}\left(e^{i\varphi_{00}},e^{i\varphi_{01}},e^{i\varphi_{10}},e^{i\varphi_{11}}\right)$, where the subscripts of $\varphi_{ct}$ are the states of the control and target modes. Of the four phases, three are removable by a global phase and single-qubit rotations, and thus the only phase which cannot be removed is

\begin{equation}
  \Phi \equiv \varphi_{00}+\varphi_{11}-\varphi_{01}-\varphi_{10},
\label{eq:Phi}
\end{equation}

which, after the correction, allows us to express the evolution as $\mathrm{diag}(1,1,1,e^{i\Phi})$. If we take phases which would give $\Phi=\pi$, this gate would be a CZ gate.

There is one fundamental problem with this simple approach. For state $\ket{00}$ the evolution of the state is trivial, and for states $\ket{10}$ and $\ket{01}$ the evolution starts from the two states of the $\mathcal{M}_1$ manifold, which evolve at the same rate. However, the $\ket{11}$ state is part of the $\mathcal{M}_2$ manifold, which evolves at a rate which is higher than $g_t$ by a factor of $\sqrt{2}$. Since the gate must return every input to its initial state at the same
time, a single exchange segment cannot serve both manifolds: when $\mathcal{M}_1$ completes
a cycle, $\mathcal{M}_2$ does not. Thus, the excitation rotation step must be made more complex.

\subsubsection{Composite Structure}

Let us count the conditions on the excitation rotation step. First we require that the total supplied phase $\Phi$ is $\pi$. Then, for the manifolds $\mathcal{M}_1$ and $\mathcal{M}_2$ their unitary evolution matrices $U_1$ and $U_2$ must be diagonal, meaning that each initial state ends up in an identical final state after excitation rotation. This translates to zeroing the real and imaginary parts of the off-diagonal elements, which for two matrices is equivalent to four conditions. Along with the first condition, this means we must have five degrees of freedom in the construction of the excitation rotation step.

\begin{figure*}
    \centering
    \includegraphics[width=1\linewidth]{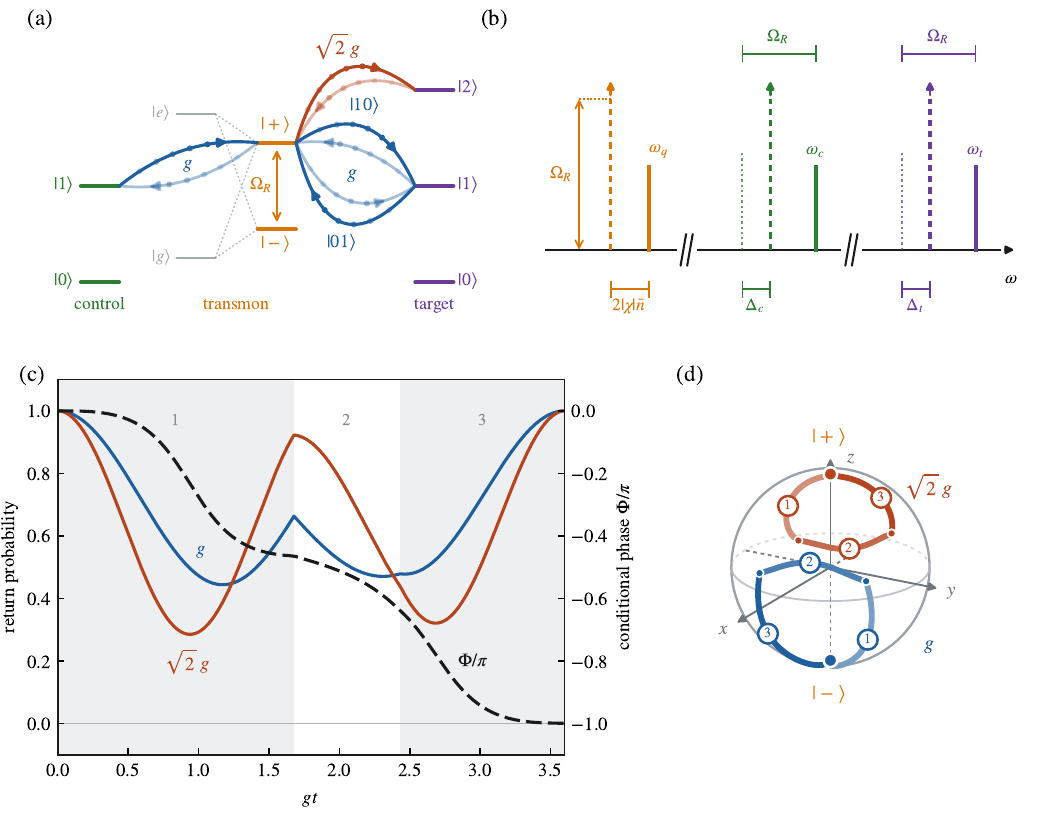}
    \caption{Schematic Mechanism of the Conditional Phase Gate. Components are colored in green, purple, and orange for control mode, target mode, and transmon, respectively. One-photon $\mathcal{M}_1$ and two-photon  $\mathcal{M}_2$ manifolds are colored in blue and red, respectively. (a) Level scheme. Solid horizontal lines represent the energy of different states. Curved directional lines represent paths of the excitation between energy levels, where translucent lines represent the paths back. The gray lines represent the natural states of the transmon, and the dotted lines represent their conversion to the dressed states via Rabi drive. The gate operates by moving excitations back and forth, finishing in the original state but with a conditional phase. When there is an excitation in the control, it passes from the control to the dressed states, as shown on the left. If the modes were initially in the $\ket{11}$ state, the excitation moves back and forth along the red line. Otherwise, initial $\ket{10}$ and $\ket{01}$ are moved back and forth along their respective blue lines on the right. These curved lines on the right are performed by three composite steps, described in more detail below. The inputs $\ket{10}$ and $\ket{01}$ differ in where the excitation starts. For $\ket{10}$ it starts in the
control and
reaches $\ket{+}$ through the swap on the left, while for $\ket{01}$ it starts in the target, with the
transmon in $\ket{-}$, and the swap does not act on it. In any case, if there is an excitation left in the dressed states, it is moved back to the control mode. (b) Drive tones in frequency. The transmon drive is a constant Rabi drive with a cancelled Stark shift, and is on throughout the gate. The other drives on the control and target are turned on as necessary, with different parameters depending on the step. For the control mode drives, they are simple $\pi$ pulses. For the target mode drive, it is a three part composite drive with three different sets of drive detunings $\Delta_i$ and section duration $T_i$. When no interaction is required, the detuning parameter $\Delta$ is increased to maintain a constant Stark shift without driving the exchange. The control drive detuning will also be used for a slight optimization of the gate (Sec.~\ref{sec:operating}). (c) Simulated evolution of the two manifolds for a closing three-segment block at $gT=3.6$, in the two-level model. Return probabilities for both manifolds finish at $1$, and the conditional phase acquired is shown to be $\Phi=-\pi$. Time is normalized by the coupling rate. (d) Schematic evolution of the state on the Bloch sphere for the initial states $\ket{11}$ and $\ket{01}$. Controlling the detunings and duration during each step, both manifolds return to their initial states following evolution. The $\ket{10}$ initial state is not shown but must return just as $\ket{01}$.} 
    \label{fig:1}
\end{figure*}

One structure which allows us to achieve five degrees of freedom is a composite construction~\cite{Levitt1986,Brown2004} of the excitation rotation step. Consider a structure in which the total step duration and drive amplitudes are fixed. This step is divided into three segments, each of which has its own duration $T_i$ and detuning $\Delta_i$. These are two parameters per segment, meaning six degrees of freedom, minus one for the total duration constraint. The detuning allows for complete rotations on the effective Bloch sphere, and this means that there should exist a set of parameters $\{T_i,\Delta_i\}_{i=1,2,3}$ with a fixed total step duration $T$ that allows both manifolds to return to their initial state while having acquired the required phase [Fig.~\ref{fig:1}(c,d)]. The same problem arises in trapped-ion gates on a shared phonon mode, where it was solved by composite sideband pulses with phase steps~\cite{ChildsChuang2000,SchmidtKaler2003}. Here the amplitude is constant and the freedom is in the detunings. 

While it could be possible to use fewer segments by varying the amplitude of the drive tones, this would be experimentally more difficult as instead of cancelling the Stark shift once, it would need to be dynamically cancelled per segment. Similarly, additional segments would not necessarily provide improved performance, as the conditions are the same. Thus, this structure provides a viable candidate for a CZ gate. In the sections that follow we shall analyze its performance via optimization and numerical simulations.

\section{Simulations and Optimizations}\label{sec:errors}
We will simulate the dynamics of the gate, first with the simple Hamiltonian of Eq.~\eqref{eq:Hcontrol}, and then adding and changing terms representing more realistic systems. The dispersive shift $\chi$ for both modes is chosen to be identical at $\chi/2\pi=-0.5~\mathrm{MHz}$, although it is important to note that this gate can be optimized for modes with unequal $\chi$ values. All simulations were performed with QuTiP~\cite{Johansson2013,Lambert2026}.

Optimization is performed by defining the coherent error $1-\mathcal{F}_{\mathrm{coherent}}$, where $\mathcal{F}_{\mathrm{coherent}}$ is the average gate fidelity~\cite{pedersen2007fidelity} defined as

\begin{equation}
  \mathcal{F}_{\mathrm{coherent}} = \frac{\left|\mathrm{Tr}\,M\right|^{2}+\mathrm{Tr}\,M^{\dagger}M}{d(d+1)},
  \qquad d=4,
\label{eq:fidelity}
\end{equation}

for $M\equiv U_{\mathrm{CZ}}^\dagger U$, where $U_{\mathrm{CZ}}$ is the intended $\mathrm{CZ}$ evolution and $U$ is the simulated evolution of each set of initial states, after removing the phases $\varphi_{00}$, $\varphi_{01}$, and $\varphi_{10}$ by single-qubit $Z$ rotations and a global phase. The coherent error was used specifically in simulations without decoherence in order to optimize parameters that exist on a continuous parameter space, and that do not directly affect gate duration scaling, such as the optimization of the target block for closure, i.e. the return of both manifolds to their initial states. This is because the coherent error is inexpensive to compute.

For optimizations with decay a different approach was used. The decay times for the transmon and cavity were chosen to be $T_1=150~\mathrm{\mu s}$, $T_2^E=200~\mathrm{\mu s}$ and $T_1^{\mathrm{cav}}=2~\mathrm{ms}$, with no pure dephasing of the cavities, which represent common values for transmons and 3D cavities today~\cite{Place2021,Reagor2016,Ganjam2024,Milul2023}. Specifically, $T_2^E$ is used since the constant Rabi drive of the gate decouples low-frequency dephasing~\cite{Yan2013}, and we therefore take the echo dephasing time as the representative one; a spin-lock measurement on our device supports this choice (Sec.~\ref{sec:experiment}). For optimizations which affect the gate duration scaling the sweep was performed on a closed parameter set using a metric which we call the complete error. The complete error is computed by running the input state $\ket{\psi_{+}}=\ket{+}_L\ket{+}_L$ through a simulation of the gate with decoherence, which gives a density matrix $\rho_+$. Projecting the final state, after the same single-qubit $Z$ rotations, on the expected state $\ket{\psi_{\mathrm{CZ}+}}=\mathrm{CZ}\ket{\psi_+}$ we get a definition of fidelity including decoherence

\begin{equation}
  \mathcal{F}_{\mathrm{complete}} = \bra{\psi_{\mathrm{CZ}+}}\rho_+\ket{\psi_{\mathrm{CZ}+}},
\label{eq:CompleteFidelity}
\end{equation}

where the complete error is $1-\mathcal{F}_{\mathrm{complete}}$. A single input is sufficient here, since in the full dual-rail model $\mathcal{F}_{\mathrm{complete}}$ is the
process fidelity of the gate, as we show in Sec.~\ref{sec:fullmodel}.

The parameter space optimizations will thus be performed using the coherent error, while the complete error remains the primary metric for gate performance. Since the coherent error does not penalize the gate duration, the operating point achieved via optimization of the coherent error should also be optimized with regards to the complete error.

\subsection{Two-Level Transmon}
For simulating this simple system using Eq.~\eqref{eq:Hcontrol}, parameter optimization was performed on the $\Delta_i$ and $T_i$, for a given total composite block time $gT$, where for universality it is always expressed normalized with $g$, since it acts as a timescale constant. The initial parameters were chosen as $\bar{\alpha}=1.68$, after an experimental working point achieved in our laboratory, with $\OR/2\pi=60~\mathrm{MHz}$ as an achievable Rabi frequency which satisfies the rotating-wave approximation (RWA) since $g\ll\OR$. Performing the optimization, closure was first achieved at $gT = 3.6$. Minimizing the block duration, the shortest block that closes both manifolds exactly is $gT \approx 3.49$, and this value did not decrease when segments were added. The operating point of Sec.~\ref{sec:operating}, which is optimized on the coherent error in the full model with the segment phases free, is slightly shorter. For comparison, the composite sideband block of Ref.~\cite{ChildsChuang2000} lasts $(1+\sqrt{2})\pi/2\approx3.79$ in these units.

Following this optimization, sweeps were performed for $\OR/2\pi\in[25,60]~\mathrm{MHz}$ and $\bar\alpha\in[1.7,4.0]$, in which $\bar{\alpha}=3.4$ was optimal, and $\OR/2\pi=60~\mathrm{MHz}$ remained the best candidate. It is worth noting that the highest $\OR$ being the optimal candidate at this point is expected, since in this model only the counter-rotating terms reduce the fidelity. We will now introduce the $\ket{f}$ state as a factor further affecting the choice of $\OR$.

\subsection{Three-Level Transmon}

Introducing the $\ket{f}$ state into the simulation, an additional optimization sweep was performed on the same $\OR$ and $\bar{\alpha}$ values along with the transmon anharmonicity values $\alpha_{\rm anh}/2\pi\in[-300,-200]~\mathrm{MHz}$. With the swap tones on the sideband, the best candidate was $\OR/2\pi=40~\mathrm{MHz}$, $\bar{\alpha}=3.2$, and $\alpha_{\rm anh}/2\pi=-300~\mathrm{MHz}$. Although the anharmonicity value sits at the edge of optimization values, it was kept at this value, since this represents a typical anharmonicity achievable for a standard transmon. As achieving this method with simple, non-tunable components was part of our goals, we retain this value as an upper limit on the anharmonicity, although a larger anharmonicity would improve the gate. The dispersive shift of the $\ket{f}$ level is taken as $\chi_{ef}=\chi_{ge}$; re-optimizing the final operating point for $\chi_{ef}/\chi_{ge}=0.57$ and $2$ changes its complete error by about $1\%$.

\subsection{Detectability}

An important advantage of the dual-rail architecture is the detectability of photon erasure errors~\cite{Wu2022,Teoh2023,Chou2024,deGraaf2025}. Since each
  dual-rail pair holds exactly one photon between operations, a photon number check (performed, for example, by checking the dispersive detuning frequency of an ancilla coupled to both modes in the pair) can detect whether a photon erasure has occurred. 

Additionally, the gate is designed such that the ancilla returns to the dressed state $\ket{-}$. After the gate the Rabi drive is ramped down and a $\pi/2$ pulse maps $\ket{-}$ and $\ket{+}$ onto $\ket{g}$ and $\ket{e}$, so that a measurement of the ancilla heralds an additional class of errors: if the ancilla is found in $\ket{e}$, the gate has failed.

Therefore, in the analysis of the operating point of the gate and its parameters, we will analyze not only the total error, but also how much of the error is heralded. In particular, we will show how much a measurement of the ancilla increases the heralded fraction of the error. We call the part of the complete error in which at least one of the checks fires the heralded error, and the remainder the unheralded error.

\subsection{Operational Concerns}

To model the gate as it would be played in the laboratory, we need to address two concerns regarding the actual application of the gate.

\subsubsection{Sideband Switching}
\label{sec:switching}
Our model so far assumed that the Stark shift is cancelled continuously, so
that the Rabi frequency stays constant. Switching a rail off by emptying its
cavity would change the Stark shift, and thus detune the Rabi drive and alter
the Rabi frequency. Instead, both rails stay displaced for the whole gate. When
a rail is idle its tone is parked a further $\Xi$ from its sideband, and it
returns to the sideband, up to the detunings $\Delta_i$, when the rail is
active. Each switch is a frequency chirp of duration $t_c$ at a constant field
magnitude, so the drive amplitude follows the tone frequency, and the park sets
the peak drive, a factor $(\OR+\Xi)/\OR$ above the hold. The switch, and the
way phases are applied within this scheme, are described in
Appendix~\ref{app:switching}.

A parked rail still shifts the dressed splitting, i.e. the energy difference
between the dressed states $\ket{+}$ and $\ket{-}$, by $\sim g^2/\Xi$, and a parked
tone at $|\alpha_{\rm anh}|\pm\OR/2$ from the cavity
resonantly drives transitions to the $\ket{f}$ level, which bounds $\Xi$ from above. The chirp
time is limited from below by parasitic transitions and by the
frequency-dependent gain of the drive chain (Appendix~\ref{app:calib}). $t_c$
and $\Xi$ are therefore optimization parameters, both here and on hardware.

\subsubsection{Hardware Grid and Full Dual-Rail Model}
\label{sec:fullmodel}

The gate must also be playable by a realistic arbitrary waveform generator
(AWG). We model each cavity's drive chain as a linear filter on the drive
$\epsilon(t)$: samples at $1$~GS/s, an analog output band $B$, and a
pre-distortion that delivers a calibrated response across the band. The
residual between the delivered and the intended drive acts on the cavity as an
additional drive. Two results follow. With $4$~ns chirps to a $45$~MHz park, the
gate is unaffected down to $B\approx100$~MHz. Additionally, since the waveform
is band-limited, its timing is carried by the sample values, and segment
durations therefore need not fall on the sample grid.

The gate parameters are optimized on the coherent error in a model with a
three-level transmon and the two addressed modes. The complete error and its
detectability are then evaluated in a model that includes all four modes, so
that the partner modes' photon loss is represented. In this model each logical state carries its own state of the partner modes, on which the gate does not act.
An amplitude which leaks from one logical state thus cannot reach another, apart from the second-order bit
flips discussed in Sec.~\ref{sec:comparison}. This means that $\mathcal{F}_{\mathrm{complete}}$, although it is
computed from a single input, is the process fidelity of the gate to the ideal CZ, Eq.~\eqref{eq:Fpro}.
Computing the process fidelity directly from sixteen input states at the operating point of
Sec.~\ref{sec:operating}, we find that the two agree to within $10^{-7}$. It also means that the partner modes
affect the complete error only through their photon loss, which accounts for $3.6\times10^{-4}$ of it, all
heralded. Without this loss, the complete error is equal to the process infidelity of the gate on the two
addressed modes alone, to within $10^{-8}$. Other couplings, such as
those to additional transmons or between modes, are not modeled.

The error budget we present is that of the gate itself, including the filling
and emptying of the cavities. We assume that the preparation of the dressed
state before the gate, the mapping of the dressed states onto $\ket{g}$ and
$\ket{e}$ before the ancilla readout, and the readout and photon-number checks
themselves are ideal. In
separate simulations of the gate with ideal square switches, the preparation
adds of the order of $4\times10^{-4}$ to the complete error, all of it heralded,
and the mapping before the readout flags a false erasure with a probability of
the order of $10^{-3}$.

\section{Operating Point}
\label{sec:operating}
The operating point of the gate was found by optimizing the three-segment block directly with a three-level transmon, with $\Delta_i=0$ for both of the control SWAP blocks, and assuming ideal non-chirped switching of the sidebands. After reaching a working point, it was further re-optimized by adding and optimizing $\Xi$ and $t_c$. Furthermore, a free detuning parameter was added to both control SWAP blocks, to compensate the
  shifts of the swap resonance by the counter-rotating terms~\cite{BlochSiegert1940,FornDiaz2010} and the $\ket{f}$ level. Additionally, a free phase parameter was added to the second control block. For ideal swaps this phase would be a single-qubit $Z$ rotation. With real
swaps, however, the small residual amplitudes left by each swap interfere
through the target block, so the phase becomes a gate parameter. Freeing it
lowers the coherent error by about $25\%$. The phases of the target segments were left free as well, and the optimum
carries two small phase kicks (see Appendix~\ref{app:switching}).

With all of these parameters free, we reach the final operating point shown in Table~\ref{tab:operating}.

\begin{table}[!t]
\caption{Operating point. Detunings from the red sideband; one carrier per rail
for the whole gate, with $4$~ns chirps to and from a park $\Xi$ below the
sideband, $2$~ns frequency ramps between target segments, and phase kicks of $-0.29$ and $-0.30$~rad at the two interior boundaries,
ramped over those $2$~ns (Appendix~\ref{app:switching}). The gate is preceded and followed by a $32$~ns fill and empty of both
rails at their park tones; errors are for the whole sequence, at
$T_1=150\,\mu$s, $T_2^{E}=200\,\mu$s, $T_1^{\rm cav}=2$~ms.}
\label{tab:operating}
\begin{ruledtabular}
\begin{tabular}{lc}
$\chi/2\pi$ (both rails) & $-0.5$~MHz \\
$\OR/2\pi$, $\alpha_{\rm anh}/2\pi$ & $40$~MHz, $-300$~MHz \\
$\bar\alpha$ ($\bar n$), $g/2\pi$ & $3.2$ ($10.2$), $1.6$~MHz \\
$\Xi/2\pi$; $t_c$ & $45$~MHz; $4$~ns \\
swap duration; detuning & $156.68$~ns; $+391.5$~kHz \\
second-swap phase & $-0.351$~rad \\
target block ($gT$) & $341.5$~ns ($3.433$) \\
$\Delta_i/g$ & $(-2.338,\,-0.543,\,-2.325)$ \\
$T_i$ (ns) & $(76.72,\,188.48,\,76.28)$ \\
Gate time, without (with) ramps & $666.8$~ns ($730.8$~ns) \\
coherent error & $1.02\times10^{-4}$ \\
\textbf{complete error} & $\bm{3.55\times10^{-3}}$ \\
heralded: cavity / +ancilla & $72.7\%$ / $87.6\%$ \\
unheralded error & $4.39\times10^{-4}$ \\
\end{tabular}
\end{ruledtabular}
\end{table}

\subsection{Operating Parameters}

The value of $\chi$ was chosen as representative of a dual-rail system. Increasing the anharmonicity $\alpha_{\rm anh}$ was found to be beneficial to the operation of this gate in the range we studied, so it was chosen to be a value typical of current transmon designs. With this $\alpha_{\rm anh}$, and with a free swap detuning, $\OR/2\pi=60~\mathrm{MHz}$ reaches the same error as $40~\mathrm{MHz}$ but with two to three times tighter Rabi-rate and timing tolerances; therefore $40~\mathrm{MHz}$ was kept. The cavity occupation $\bar{\alpha}$ accelerates the gate, but larger values require stronger drives. Stronger
  drives also bring Kerr effects and, eventually, drive-induced transmon ionization, as known from readout drives~\cite{Lescanne2019,Shillito2022,Dumas2024,Sank2016}. $\Xi$ allows for shifting the sideband such that it does not affect the system, but keeping the Stark shift constant requires increasingly larger drives. The chirp time $t_c$ was chosen to optimally transition the sidebands, though as noted above real systems with unexpected parasitic coupling might need to slow down the chirp further.

The swap duration is chosen mostly by the cavity occupation, which sets $\pi/2g=156.25~\mathrm{ns}$, though allowing the optimizer to slightly change it gave $156.68~\mathrm{ns}$. The detuning stems from three effects that shift the resonance: the counter-rotating term, the shift caused by the $\ket{f}$ state, and the effect of the parked rail. Together they amount to less than $1$~MHz. The phase of the second swap compensates the interference of the two swaps through the target block, as described above.

The target block itself, its total duration, and the durations and detunings of its different constituent blocks, are chosen to ensure closure, i.e. that both the single-photon manifold $\mathcal{M}_1$ and the two-photon manifold $\mathcal{M}_2$ return to the same state after the application of the target block. The optimization was performed by setting the total duration in terms of $gT$ with increasingly smaller values, and checking for convergence, until this total duration could no longer be decreased.

We quote two gate times, the first without ramping up the cavity drives before and after the gate, and the second with $32$~ns ramps. The ramps
  fill the cavities to $\bar{\alpha}$ before the gate and empty them afterwards; they are
  needed to operate the gate, and the gate is optimized and scored with them
  included.

\subsection{Error Budget and Tolerances}

The coherent error is strictly the infidelity caused by the control, without decoherence, while the complete error is affected both by errors caused by the control of the gate and by decoherence, as explained in Sec.~\ref{sec:errors}. We see that the complete error is significantly larger than the coherent error, which means that the gate is limited by decoherence. At the operating point $87.6\%$ of the error is heralded, $72.7\%$ by the check of the cavities alone. In terms of error correction, the gate has a heralded error of $3.1\times10^{-3}$ and an unheralded
error of $4.4\times10^{-4}$, a ratio of seven.

\begin{figure}
    \centering
    \includegraphics[width=1\linewidth]{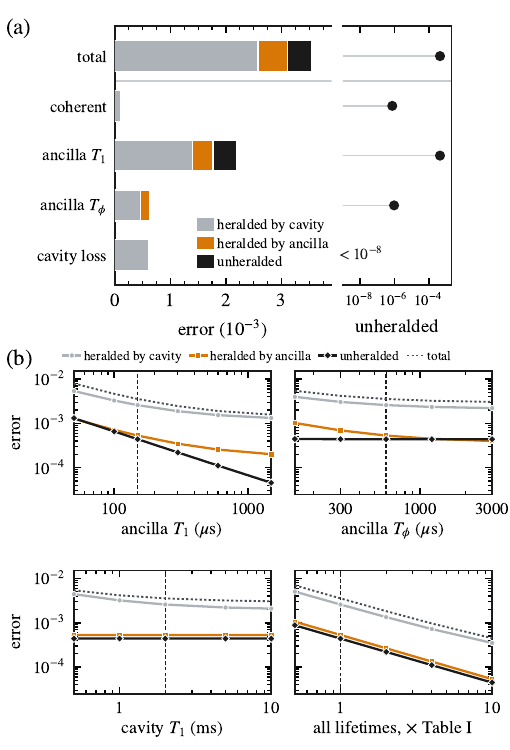}
    \caption{Error analysis of the gate. Errors heralded by the cavity, ancilla, and unheralded errors are shown in gray, orange, and black, respectively. (a) Total error, as well as total error from each source, divided by errors heralded by the cavity, by the ancilla, and unheralded errors. The unheralded errors are compared on a logarithmic scale to the right. (b) The error as a function of each lifetime; $T_\phi$ is the pure dephasing time of the ancilla. The bottom right panel represents the multiplication of all lifetimes by a factor, relative to the values of Table~\ref{tab:operating}. The dotted data line represents total error. The vertical dashed line represents the operating point. Cavity dephasing is not included.}
    \label{fig:budget}
\end{figure}

An analysis of the error and its sources is presented in Fig.~\ref{fig:budget}. It is possible to see that most of the error from every source is heralded, and that the largest improvement would come from the ancilla $T_1$.

Another potential source of infidelity is a drift of the calibrated parameters from their nominal values. For each
  parameter we compute the drift that adds $10^{-4}$ to the coherent error
  (Table~\ref{tab:drift}).

\begin{table}[!t]
\caption{Drift that adds $10^{-4}$ to the coherent error of the operating
point. Where the response is asymmetric
both signs are given.}
\label{tab:drift}
\begin{ruledtabular}
\begin{tabular}{lc}
control & drift for $+10^{-4}$ \\ \hline
$\OR$ & $-22/+25$~kHz \\
cavity-drive amplitude & $\pm0.48\%$ \\
swap-tone detuning & $-27$/$+32$~kHz \\
target-tone detuning & $\pm23$~kHz \\
second-swap phase & $\pm0.42$~rad \\
park $\Xi$ & $\pm192$~kHz \\
Stark offset & $-232$/$+273$~kHz \\
rail-to-rail delay & $\pm0.40$~ns \\
park--sideband gain ratio $(1+\eta)e^{-i\delta\varphi}$ & \\
\quad $\eta$ & $\pm1.0\times10^{-3}$ \\
\quad $\delta\varphi$ & $\pm1.0$~mrad \\
\end{tabular}
\end{ruledtabular}
\end{table}

The different tolerances provide a framework for handling drift during the operation of the gate. It is clear that the tolerance of about $22$~kHz on $\OR$ is the most demanding. It originates in the sideband resonances of the gate, whose width is set by $g$; this, and operating points that relax the tolerance, are discussed in Sec.~\ref{sec:alternative}. Since only the splitting relative to the cavity tones matters, the drift can be tracked by measuring the splitting periodically and shifting the tone
frequencies accordingly, which is frequency control rather than amplitude
control. It is also interesting to note that the swap- and target-tone detunings have similar tolerances. This is because both are detunings of a sideband resonance of width $\sim g$. It is important to note that fast noise on the amplitude of the Rabi drive, which the spin lock does not suppress, is not included in the budget. If we model it as a dephasing of the dressed states with a time $T_\Omega$, it raises the complete error to $3.76\times10^{-3}$ for $T_\Omega=3$~ms and to $4.18\times10^{-3}$ for $T_\Omega=1$~ms.

Some of the other tolerances are achievable without significant overhead, such as the second-swap phase, the $\Xi$ parking frequency or the offset in the Stark shift calibration. The rail-to-rail delay appears tight at $\pm0.40$~ns, however most hardware systems can calibrate delays orders of magnitude smaller (picoseconds), and the drift over time in this delay is expected to be much smaller, as this delay represents a difference of approximately $8$~cm of cable length.

In order to analyze the tolerances, we also present a simple model of the difference in the amplification chain between the sideband frequency and the park frequency. In this model, the ratio in amplification is $(1+\eta)e^{-i\delta\varphi}$, where $\eta$ represents a change in pure gain, and $\delta\varphi$ is a phase mismatch. The tolerances for these parameters are tight, and cannot be met by a calibration of the drive chain alone. However, they can be calibrated in situ, in a procedure we describe in Appendix~\ref{app:calib}. Additionally, we demonstrated numerically that if the in situ calibration requirements cannot be met, it is possible to relax them by increasing the chirp time $t_c$. The values in Table~\ref{tab:drift} are for the operating point, i.e. for $t_c=4$~ns. Increasing $t_c$ to $8$~ns increases the tolerance by a factor of about two, at the cost of a slight increase in the complete error. This relaxes the requirements of the calibration procedure.

\section{Experimental Demonstration}
\label{sec:experiment}

\begin{figure}
    \centering
    \includegraphics[width=1\linewidth]{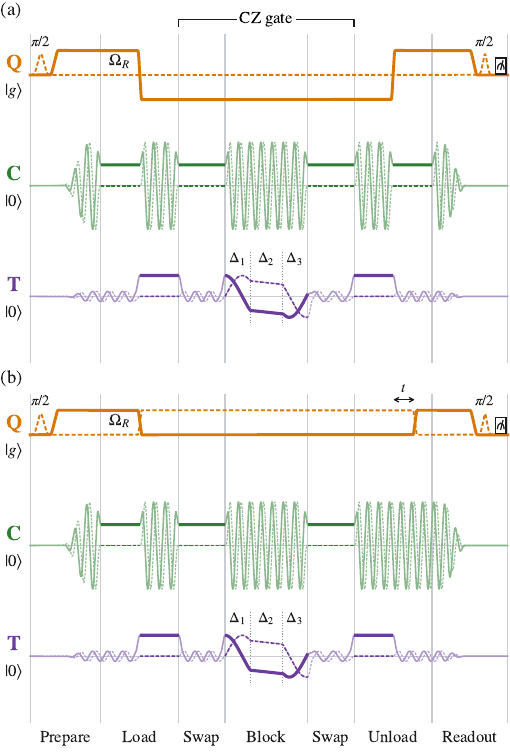}
    \caption{Schematic pulse sequences played on the device. The rows are the drives of the
    transmon (Q), the control rail (C) and the target rail (T), where solid and dashed lines are the in-phase and quadrature components, respectively. On the transmon row the first $\pi/2$ pulse followed by the Rabi drive locks the transmon in $\ket{+}$. The drive of
    each rail oscillates
    while the tone is parked away from the sideband (pale), and is flat while the tone is on the sideband
    (bold). The three segments of the target block rotate at their detunings $\Delta_i$. Finally, the
    transmon is mapped back by the second $\pi/2$ pulse and read out. (a) Measurement of a return
    probability, here of $\ket{11}$. A swap on the control rail loads the excitation of the transmon into it.
    A jump of $\pi$ in the phase of the Rabi drive exchanges $\ket{+}$ and
    $\ket{-}$ and thus excites the transmon again, and a second swap loads the target rail. After the gate
    the rails are unloaded in the reverse order. (b) Measurement of the phase of the target, with a photon in
    the control rail. The Rabi phase jump is of $\pi/2$ so
    that the second swap loads a superposition into the target rail. After the gate the target rail is
    unloaded, the jump back is delayed by a time $t$, which is varied in order to sample a Ramsey fringe.
    The control rail is not unloaded (Appendix~\ref{app:fidelity}).}
    \label{fig:pulses}
\end{figure}

We implemented the gate on an existing device in our laboratory, a sapphire chip carrying a transmon and a
stripline readout resonator, inserted into a flute cavity~\cite{chakram_seamless_2021} to whose modes the
transmon couples (Appendix~\ref{app:device}). Two of the cavity modes serve as the control and target
rails, and the parameters of the device and of the gate played on it are listed
in Table~\ref{tab:device}. The device has no partner rails, and thus the gate acts between two
single-rail Fock qubits, without erasure detection. Since the partner rails are only spectators of the
gate (Sec.~\ref{sec:theory}), the gate dynamics are the same as for the
dual-rail gate. In particular, the process fidelity of the gate on the two modes, which is what we measure, is the complete
fidelity of the same gate on a dual-rail device, apart from the photon loss of the partner rails
(Sec.~\ref{sec:fullmodel}) and from the filling and emptying of the cavities, which the measurement does not
include (Appendix~\ref{app:fidelity}). The measurement tests the mechanism of the gate, and the
model of the previous sections, on hardware. The full sequence played on the device is shown in Fig.~\ref{fig:pulses}.

The main difference between this device and the design of
Table~\ref{tab:operating} is the dispersive shift of the target, which is sixty
times smaller. Since $g=|\chi|\bar\alpha$, equal exchange rates on both rails
require $\bar\alpha\propto1/|\chi|$. As such, the target holds hundreds of photons
during the gate, while the control holds less than one. The exchange rate we
could reach was limited by the drive available on the target. Since the
gate of Sec.~\ref{sec:theory} depends on $g$ only through the products $gT_i$
and the ratios $\Delta_i/g$, a lower rate simply stretches all durations as
$1/g$. As a result, the gate lasts about a
quarter of the transmon's $T_1$, a fraction fifty times larger than at the
operating point of Table~\ref{tab:operating}, and we expect decoherence during
the gate to dominate its error.

\begin{table}[!t]
\caption{The demonstration device and the gate played on it, against the
operating point of Table~\ref{tab:operating}. Pairs are given as control; target. A
single value holds for both. Coherence is the mean over the main data set. A negative park is above the sideband.}
\label{tab:device}
\setlength{\tabcolsep}{3pt}
\begin{ruledtabular}
\begin{tabular}{lcc}
 & Table~\ref{tab:operating} & device \\
\hline
$\chi/2\pi$ (MHz) & $-0.5$ & $-0.343$; $-0.008$ \\
$\alpha_{\rm anh}/2\pi$ (MHz) & $-300$ & $-270$ \\
$\bar\alpha$ & $3.2$ & $0.47$; $20.8$ \\
$\bar n$ & $10.2$ & $0.22$; $433$ \\
$g/2\pi$ (kHz), design & $1600$ & $183.2$ \\
\quad measured & -- & $185.4$; $169.0$ \\
$\OR/2\pi$ (MHz); $\OR/g$ & $40$; $25$ & $3.6$; $19.7$ \\
park $\Xi/2\pi$ (MHz) & $45$ & $3.9$; $-2.7$ \\
$\Delta_i/g$ & $-2.34,-0.54,-2.33$ & $2.17,0.17,2.17$ \\
block, ns ($gT$) & $341.5$ ($3.43$) & $3031.8$ ($3.49$) \\
swap; chirp; fill (ns) & $157$; $4$; $32$ & $1365$; $35$; $279$ \\
gate time (ns) & $666.8$ & $5865.7$ \\
$T_1$; $T_2^E$ ($\mu$s) & $150$; $200$ & $25.3$; $27.1$ \\
cavity $T_1$ ($\mu$s) & $2000$ & $166.6$; $147.8$ \\
gate time$/T_1$ & $0.0044$ & $0.23$ \\
\end{tabular}
\end{ruledtabular}
\end{table}

The experimental results are shown in Fig.~\ref{fig:experiment}. The gate was calibrated following the procedure of Appendix~\ref{app:calib},
as detailed in Appendix~\ref{app:expcalib}. A basic ingredient is the dressed exchange itself, shown in Fig.~\ref{fig:experiment}(a) for both rails, each
measured with the other rail displaced and parked as in the gate. With the
ancilla locked in $\ket{+}$, a tone at the red sideband swaps the excitation
into the rail and back, while with the ancilla in $\ket{-}$ nothing happens,
as expected from the dark state. The Stark shift of the displaced rails is cancelled by detuning the Rabi drive by $\delta_{\rm ss}$ of
Eq.~\eqref{eq:stark}. The correction is computed from the measured $\chi$ and the chosen $\bar{\alpha}$, and is then scaled by a factor calibrated in the gate itself, by requiring that the conditional phases measured on the two rails agree. This removes a residual tilt of the dressed axis. The conditional phase is then set to $\pi$ in situ, by a common offset of all cavity tones from the dressed splitting (Appendix~\ref{app:expcalib}).

Fig.~\ref{fig:experiment}(a) also shows that the two rails exchange at different rates: the target is $8\%$
slower than the design rate, which sets every duration of the gate (Table~\ref{tab:device}). The model of the
device uses the measured rates, and the conditional phase is calibrated in situ for them. In the model the
mismatch changes the process fidelity by about $0.01$ (Appendix~\ref{app:expcalib}).

The composite block relies on the two manifolds exchanging at the rates $g$ and $\sqrt{2}g$. We measured this
directly on the target [Fig.~\ref{fig:experiment}(b)]: with one photon loaded, the exchange
$\ket{1,+}\leftrightarrow\ket{2,-}$ oscillates faster than
$\ket{1,-}\leftrightarrow\ket{0,+}$ by a ratio of $1.431\pm0.006$, close to
$\sqrt{2}$. Additionally, we measured the lifetime of the spin-locked ancilla with both
rails displaced and parked as in the gate. It is $37.2\pm2.7~\mu$s in $\ket{+}$
and $28.8\pm2.2~\mu$s in $\ket{-}$, compared to a Ramsey $T_2^*$ of $9.4~\mu$s
and $T_2^E$ of $27.3$ and $30.8~\mu$s measured alongside. The continuous drive thus protects the
ancilla from the low-frequency noise that limits $T_2^*$, as assumed in the
model of Sec.~\ref{sec:errors}.

We measure the gate through the ancilla: states are prepared in
the ancilla, swapped into the rails, and read back the same way. We characterize the gate
by its process fidelity $F_{\rm p}$ to an ideal CZ, defined in
Appendix~\ref{app:fidelity}. Since the CZ only adds phases to the basis states
$\ket{00}$, $\ket{01}$, $\ket{10}$ and $\ket{11}$, $F_{\rm p}$ is set by how
well each basis state returns to itself, and by how much of the coherence
between each pair of basis states survives the gate with the phase of the CZ.
We measure each of these as the ratio of a sequence with the gate to the same
sequence without it, so that $F_{\rm p}$ describes the gate alone.

\begin{table}[!t]
\caption{The measured gate, main data set, against the model of this device,
which uses the measured exchange rates of Table~\ref{tab:device} and the
coherence times measured at the start of the data set. The errors of the
measured $F_{\rm p}$ are statistical and systematic
(Appendix~\ref{app:fidelity}). $\Phi$ is set by the in situ calibration (Appendix~\ref{app:expcalib}), so the model has no entry for it.}
\label{tab:expresults}
\begin{ruledtabular}
\begin{tabular}{lcc}
 & measured & model \\
\hline
$\Phi_t/\pi$; $\Phi_c/\pi$ & $0.959\pm0.007$; $0.964\pm0.006$ & -- \\
$F_{\rm p}$ & $0.730\pm0.005\,^{+0.00}_{-0.03}$ & $0.778$ \\
$F_{\rm p}$ without decoherence & -- & $0.937$ \\
\end{tabular}
\end{ruledtabular}
\end{table}

The main data set consists of 31 complete repetitions of this measurement. Fig.~\ref{fig:experiment}(c) shows the conditional phase as it
appears in the coherences: when the other rail holds a photon, the coherence of
each rail is flipped by $0.96\pi$. The measured returns and coherences are
shown in Fig.~\ref{fig:experiment}(d), where the negative coherences of $\ket{11}$ are the
signature of the CZ. The process fidelity is
$F_{\rm p}=0.730\pm0.005$ (Table~\ref{tab:expresults}). Another data set, taken at the same settings, gave $0.726\pm0.005$. Later data sets are discussed in Appendix~\ref{app:expcalib}.

We simulate the gate as played, with the model of
Secs.~\ref{sec:errors}--\ref{sec:operating} and the measured exchange rates and
coherence times. It predicts $F_{\rm p}=0.778$, and $0.937$ without
decoherence, which means that most of the error is decoherence
during the long gate. We can see that the simulated returns and coherences,
Fig.~\ref{fig:experiment}(e), are close to the measured ones. The difference of $0.05$ in $F_{\rm p}$ is
concentrated in the coherences between
$\ket{00}$ and the other states, and its origin is not identified (Appendix~\ref{app:fidelity}).

To summarize, the measurement demonstrates the dressed exchange on both rails, the $\sqrt{2}$ ratio between the
two manifolds, the conditional phase, and a process fidelity limited by decoherence during a gate that lasts a
quarter of the ancilla's $T_1$. The model accounts for most of the measured infidelity, $0.22$ of $0.27$,
which supports its use for the operating points of Secs.~\ref{sec:operating}
and~\ref{sec:alternative}, where the gate is fifty times shorter relative to
the ancilla's lifetime. 

\begin{figure*}
    \centering
    \includegraphics[width=1\linewidth]{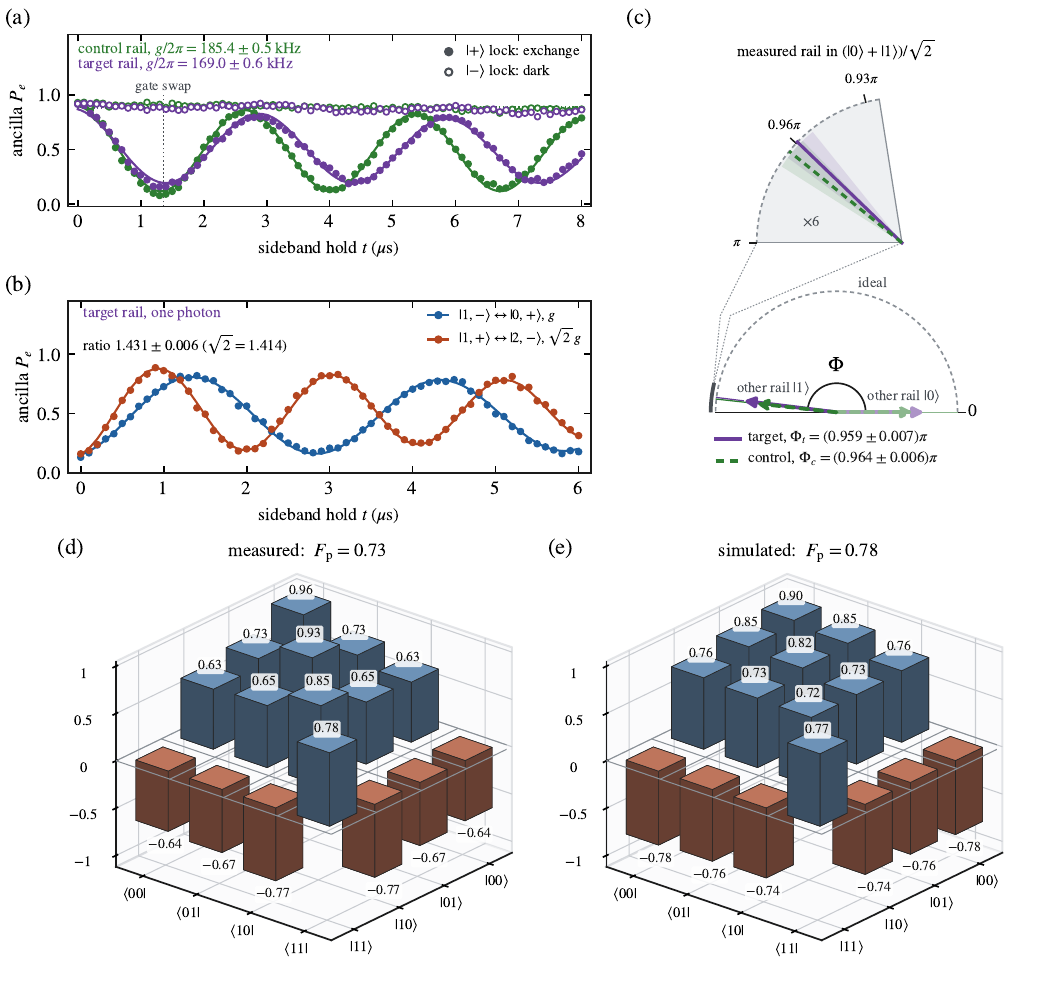}
    \caption{Experimental demonstration of the gate. Control rail in green,
    target rail in purple. (a) The dressed exchange, measured in the
    configuration of the gate at the displacements of the main data set:
    excited population of the ancilla after a sideband tone of duration $t$,
    with the ancilla locked in $\ket{+}$ (filled) or in the dark state
    $\ket{-}$ (open), and the other rail displaced and parked. Lines are fits.
    The dotted line marks the swap duration of the gate, $\pi/2g$ at the design
    rate of $183.2$~kHz. (b) The two manifolds, measured on the target rail with one photon loaded: excited population of the ancilla
after a sideband tone of duration $t$, for the exchange $\ket{1,-}\leftrightarrow\ket{0,+}$ at the rate $g$
(blue) and $\ket{1,+}\leftrightarrow\ket{2,-}$ at $\sqrt{2}g$ (red). Lines are fits, and the ratio of the two
rates is $1.431\pm0.006$. (c) The conditional phase: the coherence of the target
    (purple, solid) and of the control (green, dashed) after the gate, with the
    measured rail prepared in $(\ket{0}+\ket{1})/\sqrt{2}$ and the other rail in
    $\ket{0}$ (light) or $\ket{1}$ (dark). The arrow length is the fraction of
    the coherence that survives the gate, its angle is the phase, and the
    dashed semicircle is the ideal. The region near $\pi$, marked on the
    semicircle, is shown magnified six times in angle above it (dotted
    lines), with both measured phases and their errors (shaded). (d) The
    measured process matrix of the gate in the basis
    $\{\ket{00},\ket{01},\ket{10},\ket{11}\}$, real part, with the zero plane
    as a grid and the value of each element printed at the end of its bar. Red
    bars are the coherences between $\ket{11}$ and the other states, whose
    negative sign is the conditional phase; for an ideal CZ every bar is
    $\pm1$. (e) The same matrix simulated for this device, at the measured
    exchange rates and coherence times.}
    \label{fig:experiment}
\end{figure*}

\section{Alternative Operating Points}
\label{sec:alternative}

The error of the operating point of Table~\ref{tab:operating} is set almost
entirely by decoherence, and its most
demanding requirement is the stability of the Rabi rate. In this section we
explain the origin of that requirement and present three alternative operating
points, each optimized and scored as in Sec.~\ref{sec:operating}
(Table~\ref{tab:alternative}).

Every exchange in the gate is a sideband resonance between a cavity tone and
the dressed splitting. Let us consider a change $\delta$ of the Rabi rate while
the tones are held fixed. All of the tones are then detuned by the same amount:
in Eq.~\eqref{eq:Hdet} the detuning of each segment becomes $\Delta_i+\delta$,
the swaps are detuned by $\delta$, and the tone phases drift by $\delta t$
relative to the dressed frame. As described in Sec.~\ref{sec:theory}, the
rotation axis and rate of every manifold are set by $\Delta/g$, and every
duration is a multiple of $1/g$. This means that the gate depends on $\delta$ only through $\delta/g$. Additionally, since the ideal gate is a maximum of the
fidelity, the added error is quadratic in $\delta/g$. The tolerance in
frequency is thus proportional to $g$, with a prefactor set by the shape of the
waveform.
We have verified this numerically: the swaps and the target block contribute
comparably, the tolerance grows with $g$ at a fixed ratio $\Omega_R/g$, and it changes little when $\Omega_R$ is varied at fixed $g$. It is tempting to
consider optimizing the block for robustness, but optimizing it on the coherent
error averaged over a window of Rabi rates did not widen the tolerance.

In practice, the quantity that usually drifts is the amplitude of the Rabi
drive. A fractional drift $\delta/\Omega_R$ of the amplitude shifts the
splitting by $\delta$, and thus the tolerated fractional drift scales as
$g/\Omega_R$. We can therefore relax the requirement on the drive amplitude by
raising $g/\Omega_R$. This comes at a cost, since the coherent error from the
counter-rotating terms scales as $(g/\Omega_R)^2$. However, as long as the
coherent error remains a small part of the complete error, this cost is
acceptable. There are two ways to raise the ratio: lowering $\Omega_R$, or
raising $g$. Raising $g$ also widens the tolerance in frequency and shortens
the gate. At fixed hardware, $g=|\chi|\bar\alpha$ is raised through the
displacement, and across devices through the dispersive shift.

\begin{table*}
\caption{Alternative operating points, optimized and scored as the operating
point of Table~\ref{tab:operating} (first column). The coherence times are those of Table~\ref{tab:operating}; the last rows use an ancilla with
$T_1=T_2^E=300~\mu$s and the same cavities. The Rabi-rate tolerance is the
drift that adds $10^{-4}$ to the coherent error (Table~\ref{tab:drift});
the fractional tolerance is its smaller side divided by $\Omega_R$.}
\label{tab:alternative}
\begin{ruledtabular}
\begin{tabular}{lccccc}
 & Table~\ref{tab:operating} & lower $\Omega_R$ & larger $\bar\alpha$ & \multicolumn{2}{c}{larger $|\chi|$} \\
\hline
$\chi/2\pi$ (MHz)                       & $-0.5$ & $-0.5$ & $-0.5$ & $-1.0$ & $-1.5$ \\
$\alpha_{\rm anh}/2\pi$ (MHz)           & $-300$ & $-300$ & $-300$ & $-500$ & $-500$ \\
$\bar\alpha$ ($\bar n$)                 & 3.2 (10.2) & 3.2 (10.2) & 3.81 (14.5) & 2.6 (6.8) & 2.13 (4.6) \\
$g/2\pi$ (MHz)                          & 1.6 & 1.6 & 1.9 & 2.6 & 3.2 \\
$\Omega_R/2\pi$ (MHz) ($\Omega_R/g$)    & 40 (25) & 24 (15) & 40 (21) & 65 (25) & 80 (25) \\
$\Xi/2\pi$ (MHz)                        & 45 & 45 & 54 & 73 & 90 \\
gate time (ns)                          & 666.8 & 675.2 & 564.9 & 413.3 & 336.1 \\
peak cavity drive $|\epsilon|/2\pi$ (MHz) & 274 & 221 & 357 & 359 & 363 \\
Rabi-rate tolerance (kHz)               & $-22/+25$ & $-22/+23$ & $-27/+30$ & $-42/+36$ & $-63/+40$ \\
fractional Rabi tolerance               & $5.5\times10^{-4}$ & $9.2\times10^{-4}$ & $6.8\times10^{-4}$ & $5.6\times10^{-4}$ & $5.0\times10^{-4}$ \\
coherent error                          & $1.02\times10^{-4}$ & $3.97\times10^{-4}$ & $1.53\times10^{-4}$ & $0.95\times10^{-4}$ & $1.12\times10^{-4}$ \\
\hline
\multicolumn{6}{l}{coherence of Table~\ref{tab:operating}} \\
complete error                          & $3.55\times10^{-3}$ & $3.86\times10^{-3}$ & $3.11\times10^{-3}$ & $2.33\times10^{-3}$ & $2.00\times10^{-3}$ \\
heralded (cavity + ancilla)             & 87.6\% & 88.7\% & 88.0\% & 88.2\% & 88.5\% \\
unheralded error                        & $4.39\times10^{-4}$ & $4.37\times10^{-4}$ & $3.73\times10^{-4}$ & $2.75\times10^{-4}$ & $2.30\times10^{-4}$ \\
\hline
\multicolumn{6}{l}{ancilla $T_1=T_2^E=300~\mu$s} \\
complete error                          & $2.45\times10^{-3}$ & -- & $2.17\times10^{-3}$ & $1.62\times10^{-3}$ & $1.40\times10^{-3}$ \\
heralded (cavity + ancilla)             & 91.0\% & -- & 91.4\% & 91.5\% & 91.7\% \\
unheralded error                        & $2.21\times10^{-4}$ & -- & $1.87\times10^{-4}$ & $1.38\times10^{-4}$ & $1.16\times10^{-4}$ \\
\end{tabular}
\end{ruledtabular}
\end{table*}

\subsection{Lower Rabi Rate}

The simplest way to raise $g/\Omega_R$ is to lower the Rabi rate on the same
hardware. We therefore optimized the gate at $\Omega_R/2\pi=24$~MHz. As expected,
the tolerance in frequency is unchanged, while the tolerated drift of the drive
amplitude grows by a factor of $1.7$. The cost is a coherent error of
$4.0\times10^{-4}$ and a complete error which is higher by $9\%$, although all
of the added error is heralded. Additionally, the peak cavity drive is lower,
since it scales with $\Omega_R+\Xi$. There are, however, two
costs of a lower Rabi rate which our model does not capture. First, in the
spin-locked frame the ancilla's dephasing is set by the noise spectrum near
$\Omega_R$~\cite{Yan2013}, which for $1/f$ noise grows as $\Omega_R$ is
lowered, while our
decoherence model treats the noise as white. Second, a static offset $\delta_q$ of
the ancilla frequency shifts the dressed splitting by $\delta_q^2/2\Omega_R$,
which grows as $\Omega_R$ is lowered. In essence, this point trades stability of
the drive amplitude for stability of the ancilla frequency.

\subsection{Larger Displacement}

On the same hardware and at the same Rabi rate, $g$ can be raised through the
displacement. With $\bar\alpha=3.81$ the exchange rate becomes
$g/2\pi=1.9$~MHz, and the gate shortens to $565$~ns. The complete error falls to $3.11\times10^{-3}$ and the
unheralded error to $3.7\times10^{-4}$, both by $\approx12$--$15\%$, and since
$g/\Omega_R$ grows at fixed $\Omega_R$ the tolerance widens both in frequency
and in drive amplitude, roughly in proportion to $g$. The coherent error rises
to $1.5\times10^{-4}$. The cost of this operating point is the photon number,
which grows from $10.2$ to $14.5$. This raises the peak cavity drive, and
brings the gate closer to the regime of displacement-induced Kerr terms and
drive-induced ionization of the ancilla~\cite{Lescanne2019,Shillito2022},
neither of which is included in our model.

\subsection{Larger Dispersive Shift}

Across devices, $g$ can be raised at fixed photon number through the
dispersive shift. With $\Omega_R$ and $\Xi$ kept in proportion to $g$, the
peak cavity drive $\bar\alpha(\Omega_R+\Xi)$ scales as $g^2/|\chi|$, so at a
fixed drive budget a larger shift allows a larger $g$, and thus a faster gate. We cap
the peak drive at $400$~MHz, about the largest drive amplitude reported on a storage
cavity, there for short resonant pulses~\cite{Eickbusch2022}, and take $\chi/2\pi=-1.0$ and $-1.5$~MHz. The gate
shortens to $413$ and $336$~ns and the complete error falls to
$2.33\times10^{-3}$ and $2.00\times10^{-3}$, with the coherent error unchanged,
and thus the gate remains limited by decoherence. With a $300~\mu$s
ancilla~\cite{Place2021} the faster point reaches $1.40\times10^{-3}$, of which
$1.2\times10^{-4}$ is unheralded. The tolerance in frequency widens with $g$,
while the tolerated drift of the drive amplitude is unchanged, since
$\Omega_R/g$ is. The higher Rabi rate requires the $|f\rangle$ level to be moved further away accordingly. We have thus taken $\alpha_{\rm anh}/2\pi=-500$~MHz, beyond which the error improves by less than $2\%$. Such an anharmonicity requires either a high qubit frequency or a lower
$E_J/E_C$. The latter increases the charge dispersion~\cite{Koch2007}, which
would appear as a slow offset of the ancilla frequency, and is not modeled
here. Additionally, the larger dispersive shift and drive bring the same Kerr
and ionization effects as the larger displacement.

\section{Comparison With Existing Methods}
\label{sec:comparison}

Since the cavities are linear, any entangling gate between bosonic qubits
requires a nonlinear element in the excitation path. Existing approaches
differ in which element is used and how its interaction is activated.

The closest experimental realization is the dual-rail CZ gate of
Ref.~\cite{Mehta2026}, whose swap--wait--swap structure is similar to the gate in this work. There, the control photon is swapped into a SQUID-based transmon
coupler by a flux-pumped parametric sideband. The entangling phase is then
accumulated through the coupler's static cross-Kerr shift with the target
cavity, $1.51$~MHz, during a wait of $\approx\pi/\chi$, after which the photon
is swapped back. The gate takes about $500$~ns. It has an erasure probability
of $0.53(2)\%$ per gate, measured by repeated-gate tomography, and a residual
error after erasure detection of $0.108(5)\%$ per gate, measured by interleaved
randomized benchmarking, in which the erasure probability is $0.69(2)\%$. The
residual errors are strongly biased towards dephasing, with bit flips at the
$10^{-6}$ level.

Our gate differs in two respects. First, the swaps are driven by microwave
tones on the cavities together with a continuous Rabi drive on a
fixed-frequency transmon. The only coupling used is the transmon's static
dispersive shift with each cavity, so no flux bias or flux pumping is required.
Second, the conditional phase comes from the exchange dynamics of the composite
block, not from a static cross-Kerr shift. The block takes $341.5$~ns at an
exchange rate $g/2\pi=1.6$~MHz, comparable to the cross-Kerr wait of
Ref.~\cite{Mehta2026}.

In order to compare the two gates directly, we simulate the present gate with the
coherence of Ref.~\cite{Mehta2026} and score it as that work does: erasures
are flagged by a photon-number check of the cavities alone, and the residual
error is the average gate infidelity~\cite{pedersen2007fidelity} of the
channel post-selected on passing the check. The decoherence of
Ref.~\cite{Mehta2026} is modeled channel by channel: the coupler, which plays
the role of our ancilla, with $T_1=70~\mu$s and its echo (or Ramsey) dephasing
time, and each of the four cavities with its own measured $T_1$ and $T_2$,
including cavity dephasing. The coupler's anharmonicity is not published; we
take $\alpha_{\rm anh}/2\pi=-300$~MHz, and also examine $-200$~MHz. The results are
given in Table~\ref{tab:mehta}, where the ranges cover the two assignments of
the measured cavities to the addressed and partner rails, and echo or Ramsey
dephasing of the coupler.

\begin{table}
\caption{Comparison with the flux-pumped dual-rail CZ gate of Ref.~\cite{Mehta2026}. The first row is the
measurement reported there. The other rows are simulations of the present gate at the coherence times of that
device, for the design of Table~\ref{tab:operating} and for a design re-optimized for the dispersive shifts of
that device ($g/2\pi=2.0$~MHz, $\Omega_R/2\pi=50$~MHz). Erasures are flagged by a photon-number check of the
cavities, as in Ref.~\cite{Mehta2026}. The residual error is the average gate infidelity of the runs that pass
this check (``cavity''), or that pass both this check and a readout of the ancilla after the gate
(``+ancilla'').}
\label{tab:mehta}
\begin{ruledtabular}
\begin{tabular}{lcccc}
 & gate & erasure & \multicolumn{2}{c}{residual error (\%)} \\
 & (ns) & (\%) & cavity & +ancilla \\
\hline
Measured~\cite{Mehta2026}            & $\approx500$ & 0.53\footnotemark[1] & 0.108 & -- \\
\hline
\multicolumn{5}{l}{\textit{Simulated, present gate:}} \\
Table~\ref{tab:operating} design & 667 & 0.65--0.75 & 0.137--0.146 & 0.111--0.116 \\
re-optimized for & 534 & 0.53--0.61 & 0.114--0.119 & 0.091--0.094 \\
\quad $\chi$ of Ref.~\cite{Mehta2026} & & & & \\
\end{tabular}
\end{ruledtabular}
\footnotetext[1]{Repeated-gate tomography; interleaved randomized benchmarking
gives $0.69\%$.}
\end{table}

With the design of Table~\ref{tab:operating} unchanged, the erasure rate is
$0.65$--$0.75\%$ and the residual error $0.137$--$0.146\%$, both $1.2$ to
$1.4$ times the $0.53\%$ and $0.108\%$ of Ref.~\cite{Mehta2026}. This is mostly due to the longer gate,
$667$~ns against $\approx500$~ns. The dispersive shifts of
Ref.~\cite{Mehta2026}, $1.26$ and $1.51$~MHz between the coupler and the
control and target cavities (full pulls, $\chi/2\pi=-0.63$ and $-0.755$~MHz
in our convention), are larger than those of Table~\ref{tab:operating}. Re-optimizing the gate for them,
with displacements $\bar\alpha_r=g/|\chi_r|$ that keep the exchange rate equal
on both rails, allows $g/2\pi=2.0$~MHz at $\Omega_R/2\pi=50$~MHz within a peak
drive of $341$~MHz, and shortens the gate to $534$~ns. It then reaches an
erasure rate of $0.53$--$0.61\%$ and a residual error of $0.114$--$0.119\%$,
comparable to the measured $0.53$--$0.69\%$ and $0.108\%$, without a flux pump.
A readout of the ancilla after the gate, which Ref.~\cite{Mehta2026} does not
use, flags a further $0.08$--$0.10\%$ and lowers the residual error to
$0.091$--$0.094\%$. At $\alpha_{\rm anh}/2\pi=-200$~MHz the $|f\rangle$ level
raises the coherent error of the faster gate to $4\times10^{-4}$, and the
residual error to $0.119$--$0.124\%$. It is also interesting to note that
cavity dephasing, which acts directly on the logical photon of an addressed
rail, is a large part of the residual. Without it, the residual error of the Table~\ref{tab:operating} design falls
from $0.137\%$ to $0.102\%$.

It is also of interest to see which errors remain after the erasure checks.
We find that they are strongly biased towards dephasing, as in
Ref.~\cite{Mehta2026}. The reason is that the Hamiltonian of the gate conserves
the photon number of every rail, and the partner rails are not driven. This means that, to first order, an error which passes the checks cannot move a photon between
rails, and can only change a phase. A bit flip, in which a basis input ends in a different logical state, arises only at second order, from a photon loss in a
partner rail combined with a decoherence-induced excitation of the ancilla that
is swapped into the addressed rail. Its probability is at most
$5\times10^{-7}$ at the coherence of Table~\ref{tab:operating}.

In order to analyze the phase errors, we take the input
$|+\rangle_L|+\rangle_L$ and compute the probability that the output which
passes the checks is the ideal one with a phase flip ($Z$ error) on the control
qubit, on the target qubit, or on both. With both checks, the residual average gate infidelity is $3.5\times10^{-4}$, of which $93\%$ is a $Z$
error on the control qubit. This residual is $4/5$ of the unheralded error of Table~\ref{tab:operating},
since for errors which only change phases the average gate infidelity is $d/(d+1)$ of the process
infidelity~\cite{Nielsen2002}. The mechanism of the $Z$ error is the relaxation of the ancilla. In the
dressed basis, part of this relaxation acts as dephasing between $\ket{+}$ and
$\ket{-}$, which dephases the control qubit while the ancilla holds its
excitation. With the cavity check alone the residual is
$5.4\times10^{-4}$, and is again dominated by the same error. On the hardware
of Ref.~\cite{Mehta2026} the residual is likewise dominated by dephasing, with
probabilities of $\approx8\times10^{-4}$ for a $Z$ error on the control and
$\approx3\times10^{-4}$ on the target, the latter from the dephasing of the target cavity.

It is important to note that this is a comparison between a simulation and a
measurement.
Interleaved randomized benchmarking averages over every error source of a real
device, including those absent from our model, such as Kerr terms generated by
the displacement, drive-induced transitions of the ancilla, and couplings to
other modes.

A different route to a microwave-activated gate between cavities is the controlled-phase gate of
Ref.~\cite{Copetudo2026}, which uses a microwave pump on a SQUID coupler. There, the pump is
detuned from an exchange resonance between the two cavities and the coupler, and the resulting Raman process
gives a cross-Kerr interaction of $\approx90$~kHz between the cavities, while the coupler is excited with a
probability below $1\%$. The interaction applies to multiphoton encodings as well. The gate takes
$5.2~\mu$s, with an infidelity of $3$--$4\%$ per gate, limited by the decay and dephasing which the pump
induces in the cavities. Our gate takes the opposite approach, in which the exchange is resonant and the
transmon is excited during the gate. The price is that the decoherence of the transmon enters the error
directly, and, as noted above, the strong drives of our gate may add errors which our model does not include,
as the pump does in Ref.~\cite{Copetudo2026}. What is gained is speed: the
design of Table~\ref{tab:operating} is several times shorter, $667$~ns. This trade favors erasure qubits,
since the error of the transmon is mostly heralded, while the dephasing of the cavities, which is not,
accumulates with the duration of the gate. Additionally, our gate requires only a fixed-frequency transmon,
with no flux loop.

Parametric beam-splitter interactions between cavities have been realized by
four-wave mixing in a transmon~\cite{Gao2019}, by three-wave mixing in a SNAIL
coupler~\cite{Chapman2023}, and by a differentially driven
DC-SQUID~\cite{Lu2023}.
A beam splitter alone does not entangle two dual-rail qubits. Combined with an
ancilla dispersively coupled to one cavity, however, it yields error-detectable
$ZZ_L(\theta)$ and exponential-SWAP gates~\cite{Tsunoda2023}, predicted to
reach errors at the $10^{-4}$ level after error detection. These approaches
rely on a pumped nonlinear element between the cavities, in addition to the
ancilla.

For other bosonic encodings, gates mediated directly by a dispersively coupled
transmon have been demonstrated: a $190$~ns CNOT between multiphoton cavity
qubits~\cite{Rosenblum2018}, and geometric controlled-phase gates between
binomially encoded qubits~\cite{Xu2020}. These encodings do not offer the
erasure structure of the dual-rail code. A CZ gate between single-photon modes
of a multimode resonator memory was demonstrated in Ref.~\cite{Naik2017},
through a single flux-modulated transmon and its $\ket{f}$ level.

Drive-activated qubit--resonator couplings compatible with fixed-frequency
transmons have been used before. Examples are the second-order
$|f,0\rangle\leftrightarrow|g,1\rangle$ sideband~\cite{Pechal2014,Zeytinoglu2015}
and the sideband coupling of a cavity to Rabi-dressed
states~\cite{Murch2012,hacohen2016quantum,eddins2018stroboscopic}. The former was recently used for fast swaps and state preparation in a weakly coupled multimode
cavity~\cite{Huang2026}, and for universal control of a single cavity mode~\cite{Huang2026JC}. The present
gate uses the latter. Sideband tones on a shared resonator have also been used
to entangle Rabi-driven fixed-frequency transmons, in a gate of the
M{\o}lmer--S{\o}rensen type~\cite{Lu2022}. The present gate keeps the transmon in its $g$--$e$ manifold, and the
continuous drive spin-locks it against low-frequency
dephasing~\cite{Yan2013}.

The gate replaces flux control and parametric pumping by continuous microwave
drives, a Rabi drive on the transmon and displacement drives on the cavities
whose peak amplitude is set by the park (Sec.~\ref{sec:switching}). Its two
specific requirements are the stability of the dressed splitting and the gain
and phase matching of the cavity drive chains (Table~\ref{tab:drift}).

\section{Conclusion}

We have presented a CZ gate between dual-rail cavity qubits mediated by a
fixed-frequency transmon under a continuous Rabi drive. Displacing the
cavities converts the transmon's static dispersive shift into an exchange
interaction with the dressed transmon, so that every interaction in the gate
is activated by microwave drives alone, without flux control or parametric pumping. A three-segment composite block allows the one- and two-photon
manifolds to return to their initial states simultaneously while acquiring
the conditional phase.

We implemented the gate between two cavity modes of an existing device. The measured process fidelity is
$0.730\pm0.005$, compared to $0.778$ predicted by our model for that device,
in which most of the error is decoherence during a gate that lasts a quarter of the ancilla's $T_1$. The
measured conditional phase is $0.96\pi$.

Simulating the gate on dual-rail hardware with the same model, we find a complete error of
$3.55\times10^{-3}$ in $667$~ns at typical coherence times, of which $87.6\%$
is heralded as erasures. The remaining unheralded error is set mostly by the
ancilla $T_1$, and thus the most significant improvement of the gate would come from a better ancilla. On the hardware of a demonstrated
flux-pumped dual-rail gate, the simulated gate reaches a comparable erasure rate and
residual error, with the residual error strongly biased towards dephasing.
The main requirements of the gate are a stable Rabi rate, which is relaxed by
a larger exchange rate, and matched gain and phase of the cavity drive
chains, which can be calibrated in situ.

\begin{acknowledgments}
This research was supported by the Israel Science Foundation grant No. 2225/26, and Technion's Helen Diller Quantum Center. A large language model (Claude, Anthropic) was used in this work for language
editing, for writing parts of the simulation code, and, under the direction and
supervision of the authors, for operating the measurement software and
analyzing the data of the experimental demonstration. The design of the gate
and of the experiment, and the verification of all results, are the authors',
who take full responsibility for the content of this manuscript.
\end{acknowledgments}

\appendix

\section{Sideband Switching and Phase Control}
\label{app:switching}
Let us describe how a rail is switched on and off. Both rails are driven for
the whole gate. A rail is switched off by moving its
tone a further $\Xi$ from its sideband (the park), and switched on by moving it
back, while its field magnitude $\bar\alpha$, and thus the Stark shift, stays
constant. In the frame rotating at the cavity frequency, and for a cavity decay
rate negligible compared to $\OR$, the field obeys $\dot\alpha=-i\epsilon(t)$,
with $\epsilon(t)$ the drive envelope. A field of constant magnitude,
$\alpha(t)=\bar\alpha\,e^{-i\theta(t)}$, therefore requires
\begin{equation}
  \epsilon(t)=\bar\alpha\,\dot\theta(t)\,e^{-i\theta(t)},\qquad
  \theta(t)=\theta(t_0)+\int_{t_0}^{t}\dot\theta(t')\,dt',
  \label{eq:ChirpDrive}
\end{equation}
where $\dot\theta$ is the instantaneous offset of the tone from the cavity.
The drive amplitude must track the tone frequency, $|\epsilon|=\bar\alpha|\dot\theta|$,
and its phase must be the running integral of that frequency.
Eq.~\eqref{eq:ChirpDrive} holds for any $\dot\theta$ and is exact, provided
$\alpha(t_0)=\bar\alpha e^{-i\theta(t_0)}$. At a constant tone it gives the
steady state: the tone sits at $|\dot\theta|=\OR$ on the sideband and at
$\OR+\Xi$ at the park, which means parking requires a drive larger by $(\OR+\Xi)/\OR$.

\begin{figure}
    \centering
    \includegraphics[width=1\linewidth]{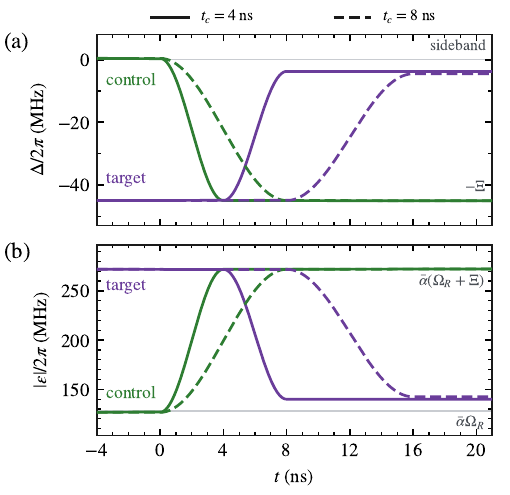}
    \caption{Chirped sideband switches between the first swap and the target
    block at the operating point, for $t_c=4$~ns (solid) and $8$~ns (dashed);
    control in green, target in purple. Time is measured from the start of the
    control's switch. (a) Detuning $\Delta(t)$. (b) Drive amplitude
    $|\epsilon(t)|$.}
    \label{fig:Chirp}
\end{figure}

With the tone at $\dot\theta=-\OR+\Delta(t)$, a switch between detunings
$\Delta_0$ and $\Delta_f$ (the park is $\Delta=-\Xi$) is a raised cosine
($\sin^2$) chirp
\begin{equation}
  \Delta(t)=\Delta_0+(\Delta_f-\Delta_0)\,
  \sin^{2}\!\left[\frac{\pi\,(t-t_0)}{2t_c}\right],
  ~ t_0\le t\le t_0+t_c,
  \label{eq:Chirp}
\end{equation}
where the $0$ and $f$ subscripts refer to the initial and final detunings, and
the phase is the integral of the detuning, continuous from $\theta(t_0)$. The
peak drive, $\bar\alpha|\dot\theta|$, is set by $\Xi$ alone, and the chirp
time $t_c$ sets the sweep rate. Fig.~\ref{fig:Chirp} shows a switch.

We will now use the same relation to describe how phases are applied. Between the segments of the
target block the tone changes frequency, here over a $2$~ns ramp. If its phase
remains the running integral of its frequency, the block is phase continuous.
A phase offset $\theta_k$ added at a boundary is a phase kick. By
Eq.~\eqref{eq:ChirpDrive}, a kick applied over a time $t_k$ shifts the tone
frequency by $\sim\theta_k/t_k$ for that time, and thus requires an
additional drive $\sim\bar\alpha\theta_k/t_k$. Do note that kicks are not required to close the block, since the five conditions of Sec.~\ref{sec:theory} are met by the
durations and detunings alone, and phase-continuous solutions exist, e.g. at
$gT=3.49$. They do, however, add freedom, and the operating point of
Table~\ref{tab:operating} carries two small kicks, $-0.29$ and $-0.30$~rad,
ramped over the $2$~ns ramps. On the demonstration device, where the target is
displaced to $\bar\alpha_t\approx21$, kicks would require a drive beyond the
range of its drive chain, and a phase-continuous solution is played
(Sec.~\ref{sec:experiment}).

The phase of the second control swap is applied in the same manner, by a
rotation of the parked control field: a chirp with $\Delta_0=\Delta_f$, in
which only the integrated detuning provides the phase difference.

\section{Calibration}\label{app:calib}

We perform the calibration in a fixed order, such that each stage fixes one
quantity using only quantities fixed before it. The first stages are
independent of the gate, while later stages use partial versions of the gate as
their own probes. Every tolerance quoted is the drift that adds $10^{-4}$ to
the coherent error (Table~\ref{tab:drift}). The tolerances are on the drift
between a calibration and the gate, not on absolute accuracy.

\subsection{Calibration Sequence}
\label{app:calibseq}

We begin by measuring the parameters of the device: the cavity frequencies, the
transmon's frequency and anharmonicity $\alpha_{\rm anh}$, each rail's
dispersive shift $\chi$, the ratio $\chi_{ef}/\chi_{ge}$, and the lifetimes. Note that $\chi$ sets each rail's displacement through
$g=|\chi|\bar\alpha$. With the measured parameters, we optimize the gate per
the design described in this work.

We then calibrate the Stark shift. Using a Ramsey measurement of the ancilla,
we measure the Stark shift as a function of the cavity drive amplitude, from
$0$ to the required value, at the sideband frequency and at the parked
frequency. This measurement both calibrates the required cancellation of the
Stark shift, and also allows for the identification of distortions in
amplification across the frequency band. Thus, by keeping the Stark shift
constant at the sideband and park frequency, at first order the gain difference
across the frequency spectrum is cancelled. Following this, we calibrate the
splitting $\OR$ while the rails are at the parked frequency, in order to
acquire the Rabi drive amplitude.

We will now calibrate the exchange itself. First, we find the polarity of the
dark state. In order to do so, we prepare the ancilla at a state excited by a
$\pi/2$ pulse, exchange excitations with the rails as in
Ref.~\cite{karaev2026analytical}, and sweep the phase of the initial $\pi/2$
pulse. Then, we excite the ancilla and switch the tone onto the sideband for a
variable time $t$ for each rail. This allows calibration of the exchange rate
to be equal to $g$ in each rail. The rates should be verified at the final
displacements, with the other rail displaced and parked as in the gate
(Appendix~\ref{app:expcalib}), after which we recalibrate the Stark shift.
Additionally, we match the gain of the drive chain between the sideband and the
park, in a procedure described in Appendix~\ref{app:fieldmatch}. Finally, with
the rails empty and the ancilla excited, we perform a swap on the control rail
while sweeping the control rail frequency, maximizing the transferred
population at the calibrated transfer time.

The last stages use the full gate. We run the gate on each basis input and
measure the return probabilities with the photon-number checks and the ancilla
readout, and re-optimize the block parameters accordingly. After the returns
are within budget, we measure the conditional phase with a Ramsey sequence on
the target with the control in $\ket{0}$, then in $\ket{1}$, and then
re-optimize the block again. A common offset of all cavity tones from the
dressed splitting serves as a single parameter that sets the conditional phase to
$\pi$ (Appendix~\ref{app:expcalib}). Each re-optimization should offer
incrementally smaller changes to the waveform, as most of it is determined by
the parameters. These re-optimizations allow for reducing the remaining
infidelity as much as possible. Lastly, we sweep the delay of the rails within
$1$~ns of each other. This should allow a further reduction of the infidelity.

Additionally, during operation, periodic recalibration against drift is necessary. In particular, the Stark shift and Rabi frequency need to remain constant, the park--sideband gain ratio model needs to be updated according to shifts in the operation of the electronics, and the detunings of the control swaps need to be recalibrated as the system drifts. On longer timescales, full recalibration according to the procedure described above is required. Nevertheless, if the system has been performing this CZ gate consistently the adjustments are expected to be minimal.

\subsection{Park--Sideband Field Matching}
\label{app:fieldmatch}

The intended field during the drive is
$\alpha_d=\bar\alpha e^{-i\theta(t)}$. With a gain error,
the steady field at the park is $(1+e_p)\alpha_d$, with
$e_p\simeq\eta-i\delta\varphi$, and at the sideband it is $\alpha_d$. A switch from sideband to park at time $t_k$ leaves the
difference behind as a free field in the rail:
\begin{equation}
  c_k=\mp\,e_p\,\bar\alpha\,e^{-i\theta(t_k)} ,
\end{equation}
with the opposite sign for the switch back. The free field oscillates at the cavity frequency and decays with the cavity's $T_1$.

In the gate it is transferred to the ancilla at the rail's next activation. With chirps the field partly
follows the drive adiabatically, so a switch leaves a fraction $F\lesssim1$
of $c_k$; the closer to adiabatic the chirp, i.e. the larger $t_c$ is, the smaller $F$.

Each switch leaves $\pm c_k$ with a phase set by the field phase $\theta(t_k)$ at that moment. Two consecutive residual fields, out and back, add when the field phase advances by an
odd multiple of $\pi$ between them, and cancel at even multiples. 

As such, this distortion can be calibrated out by applying the drive at the park, and then switching back and forth $N$ times for some large $N$. Every time a switch is performed, the field phase has advanced by $\pi$ since the previous switch. Thus the residual fields add. The occupation of the cavities after $N$ such switches can be measured with a standard dual-rail erasure check. Sweeping on $\eta$ and $\delta\varphi$, and minimizing the occupation of the rail, it is possible to calibrate the correct gain model.

As noted before, in case the system is not sensitive enough to perform the calibration, the residual field decreases with increased $t_c$. Thus it is possible to set a larger $t_c$ until the tolerance requirement is met. This procedure will also be performed periodically during operation of the gate.

\section{Experimental Details}
\label{app:exp}

This appendix describes the demonstration device and the gate played on it,
its calibration, the measurement of the process fidelity, and the other data sets taken on the device.

\subsection{Device and Implementation}
\label{app:device}

\begin{figure*}
    \centering
    \includegraphics[width=0.95\linewidth]{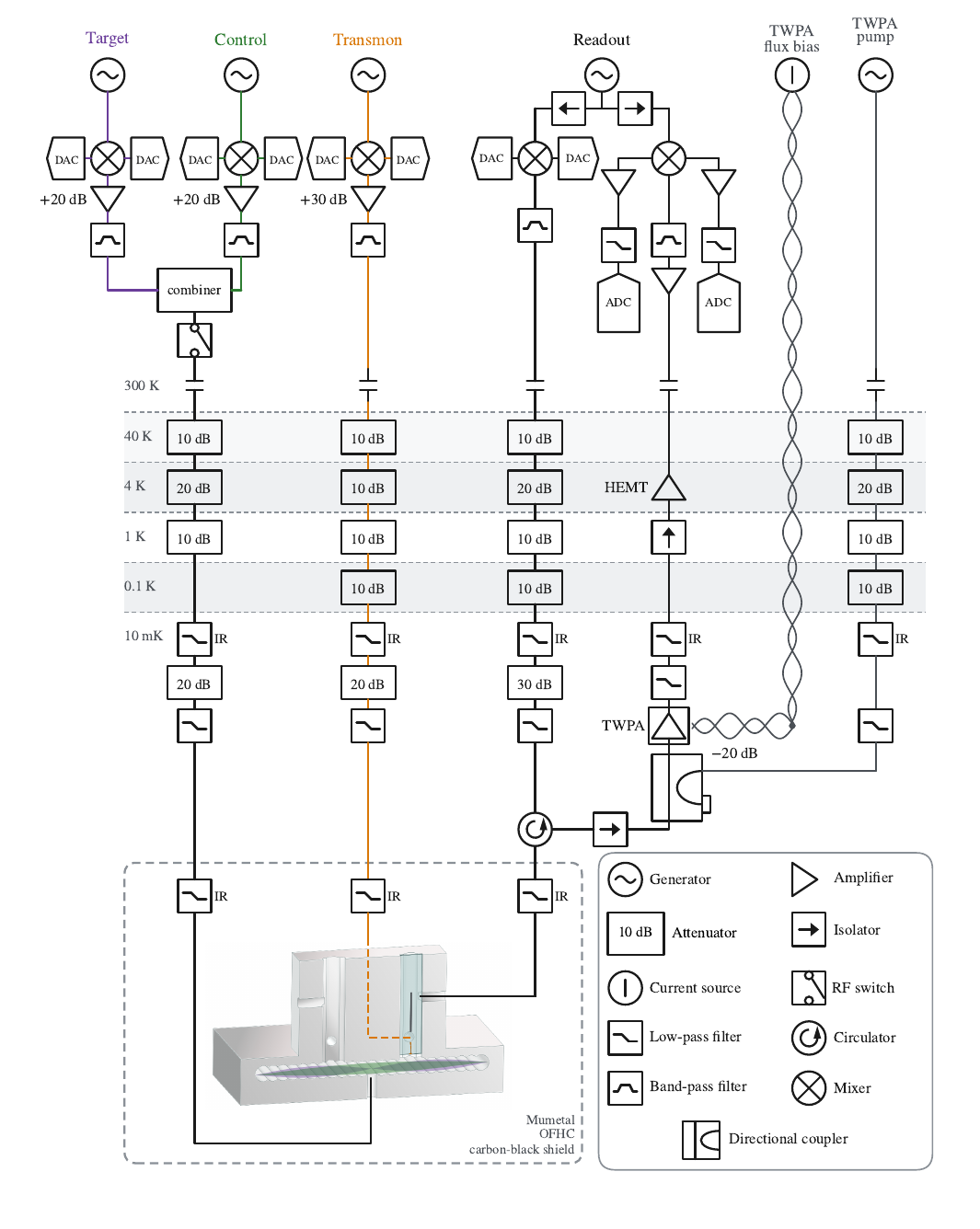}
    \caption{System wiring, identical to that of
    Ref.~\cite{karaev2026analytical}. The control, target and transmon drives
    are colored green, purple and orange, respectively, and the shared drive
    line of the two cavity modes in black. Each block on a fridge line is the
    attenuator of that temperature stage, with its value; IR marks infrared
    filters. Bottom left: cross section of the flute cavity, with the field
    profiles of the control ($\mathrm{TE}_{101}$, green) and target
    ($\mathrm{TE}_{102}$, purple) modes, the transmon (orange) and the
    readout resonator (gray) on the sapphire chip. The transmon line, dashed,
    passes behind the cavity wall.}
    \label{fig:wiring}
\end{figure*}

The device is the aluminum flute cavity~\cite{chakram_seamless_2021} of
Ref.~\cite{karaev2026analytical}, with the same wiring, shown in
Fig.~\ref{fig:wiring}. A sapphire chip inserted into the cavity holds an
aluminum transmon and a stripline readout resonator. The transmon chip,
however, was replaced, and the transmon used here has a lower frequency,
$\omega_q/2\pi=5.676$~GHz, with $\alpha_{\rm anh}/2\pi=-269.9$~MHz. Its lifetimes
during the main data set were $T_1=25.3\pm3.3~\mu$s, $T_2^E=27.1\pm2.7~\mu$s
and $T_2^*=5.2$--$5.5~\mu$s, where the errors are the spread between measurements.
The control rail is the $\mathrm{TE}_{101}$ mode of the cavity, at
$5.333$~GHz, with a photon lifetime of $166.6\pm25.2~\mu$s, and the target rail is
the $\mathrm{TE}_{102}$ mode, at $6.915$~GHz, with $147.8\pm18.0~\mu$s. Since the
control mode lies only $73$~MHz below the transmon's $e$--$f$ transition, its
dispersive shift is large, $\chi/2\pi=-0.343$~MHz with $\chi_{ef}/\chi_{ge}=-3.07$,
while that of the target is $-8.0$~kHz. The thermal population of the control
mode was $0.04$ to $0.06$. The readout resonator, at $7.672$~GHz with $\kappa/2\pi=0.76$~MHz and $\chi_r/2\pi=-0.21$~MHz, is read in
reflection through a circulator, a traveling-wave parametric amplifier (TWPA)
and a HEMT amplifier.

All elements are driven by a Quantum Machines OPX+ with an Octave
up-converter, and every waveform is played as arbitrary samples at
$1$~GS/s. The local oscillators of the Octave are internal, except that of the
readout, which is a Keysight N5183B signal generator. A second N5183B pumps the
TWPA, which is flux biased by a Keysight B2962A current source. The control and
target drives, each through its own band-pass filter, are combined at room
temperature by a Mini-Circuits ZFSC-2-10G+ power splitter used as a combiner, and pass an RF switch that
is open only while one of them is played, so that both modes share one drive
line into the cavity. The mixers of every element were verified on a Keysight
N9000B spectrum analyzer before every block of measurements. For three of the later data
sets, a Mini-Circuits ZVE-3W-83+ amplifier was added to the target's drive
chain (Appendix~\ref{app:expcalib}).

Let us explain the choice of the parks, which are set separately for each
rail. Since the drive that holds a rail is
its displacement times the offset of its tone from the cavity,
Eq.~\eqref{eq:ChirpDrive}, the large displacement of the target sets the drive
of the gate. The control is parked $3.9$~MHz ($21\,g$) below its sideband, as
in Sec.~\ref{sec:switching}, where it is driven at
$\bar\alpha_c(\OR+\Xi)\approx3.6$~MHz.

For the target, a park below the sideband would require
a drive larger still than at its sideband, where
$\bar\alpha_t\OR\approx75$~MHz. The target is therefore parked $2.7$~MHz
above its sideband, $0.9$~MHz from the cavity frequency, where its drive drops
to $\approx19$~MHz. Its drive at the sideband is thus the largest drive of the
gate, including the parks. The target is not parked at the cavity frequency
itself, where it would need no drive at all: there its field is static, and a
second-order term of the parked coupling,
$\sim(g^2/\OR)\,\tsig{z}(\ah^2+\ah^{\dagger2})$, becomes resonant and pumps the
parked target between zero and two photons. At the chosen park this term
rotates at about $\OR/2$ and averages out. Both rails stay
displaced from the fill to the empty, and the Stark shift, $-7.1$~MHz on the
ancilla and almost entirely from the target, is cancelled by detuning the Rabi
drive by $\delta_{\rm ss}(t)$ of Eq.~\eqref{eq:stark}, summed over both rails,
which follows the displacements through the fill and empty. In practice this
time-dependent detuning is written into the drive waveform as its phase,
$\int\delta_{\rm ss}\,dt$. Additionally, the target's drive chain is pre-distorted to
compensate its measured compression and amplitude-to-phase conversion.

Since the gate of Sec.~\ref{sec:theory} depends on $g$ only through the
products $gT_i$ and the ratios $\Delta_i/g$, it was not re-optimized for the device but rescaled. Specifically, every
duration scales as $1/g$ and every detuning as $g$, at a fixed $\OR/g$. The solution of
Table~\ref{tab:operating} contains phase kicks
(Appendix~\ref{app:switching}), which cannot be played on the
target, since a phase kick $\theta$ over a time $t_k$ requires a drive of
$\bar\alpha\theta/t_k$, beyond the range of the target's chain at
$\bar\alpha_t\approx21$. We therefore play the phase-continuous solution of the
three-segment block, rescaled without further optimization. Its detunings are
positive, $\Delta_i/g=(2.17,0.17,2.17)$, opposite in sign to those of
Table~\ref{tab:operating}, since the target is parked above its sideband: the
segments then lie between the sideband and the park, and the chirps to and from
them do not cross the sideband. In the model, with
both rails at the design rate and at the played tones, this solution reaches
$\Phi=0.90\pi$. It is interesting to note that designs which were further optimized,
and closed better in the model, performed worse on the device.

\subsection{Calibration}
\label{app:expcalib}

The calibration followed the sequence of Appendix~\ref{app:calib} wherever the
device allowed it. First, we measured the frequencies of the transmon and both
modes, the dispersive shifts and the lifetimes. The dispersive shift of the
control was measured by resolving its photon-number splitting, which also gave
its $\chi_{ef}/\chi_{ge}$. The gate was then rescaled to the measured
parameters, as described in Appendix~\ref{app:device}.

We calibrated the field in the target per unit of drive amplitude, and its
compression, through the Stark shift. This is because the Stark-shift
cancellation of the Rabi drive is exact only for the correct field, which means
the contrast of the swap as a function of the scale factor $s$ measures the
field. We then set the Rabi drive amplitude by the dressed splitting measured
under the gate's displacement, which is $1.9\%$ larger than the bare Rabi rate.
The polarity of the dressed states was identified by the exchange of Fig.~\ref{fig:experiment}(a), where one lock
swaps the excitation into the rail and the other leaves it in place, and a
jump of $\pi$ in the drive phase exchanges the two.

We set the displacement of each rail from its exchange rate per unit
displacement, $g/\bar\alpha$, which we measured during the first
characterization of the device with the other rail displaced and parked. For the control, $g/\bar\alpha$
in this configuration is $14\%$ larger than its dispersive shift, and the
measurement agrees within $2\%$ with later ones. For the target, the first measurement gave
$g/\bar\alpha=8.8\pm0.5$~kHz, whereas long exchange traces later gave
$8.1$~kHz, equal within $1\%$ to the target's dispersive shift. The target was
therefore displaced to $\bar\alpha_t=20.8$ instead of $22.6$. After the main data set we measured both
rails at the displacements of the gate, in the gate's configuration
[Fig.~\ref{fig:experiment}(a)]: the target exchanges at $169.0\pm0.6$~kHz,
$8\%$ below the design value of $183.2$~kHz, and the control at
$185.4\pm0.5$~kHz. The target's rate was the same within $1\%$ on every day we
measured it, including at the exact settings of the main data set, while the
control's varied by $2\%$ between days. We thus take these as the rates of the main data set.

Since every duration of the gate is set by the design rate, the target block
was played at $gT=3.22$ instead of $3.49$, which means neither manifold closes
exactly. In the model, at the coherence of the main data set, this lowers the
return probabilities of $\ket{01}$ and $\ket{10}$ by about $0.01$, and moves
$\Phi$ by $+0.10\pi$. The solution we play is the unoptimized phase-continuous
solution, rescaled to the device, and with both rails at the design rate it
reaches only $\Phi=0.90\pi$ (Appendix~\ref{app:device}). The shift therefore
brings it closer to $\pi$, and the predicted process fidelity is $0.778$ as
played, against $0.769$ at equal rates. With the two single-qubit $Z$ rotations
optimized, both are $0.778$. This small advantage of the played rates is,
however, only that of the conditional phase of an unoptimized solution, and
does not hold in general. Equal rates remain the intended setting, since only then does a single
solution of the block close both manifolds at $\Phi=\pi$. Furthermore, the tone
offset and the Stark-shift scale factor $s$ (below) were calibrated on the gate
as played, so the measured gate is calibrated for its actual rates, and the
measurement characterizes the gate that was played. We compare the two
configurations later in this subsection.

The Stark shift is cancelled by detuning the Rabi drive by $s\,\delta_{\rm ss}$,
with $\delta_{\rm ss}$ of Eq.~\eqref{eq:stark} computed from the measured
$\chi$ and $\bar\alpha$. Since a $1\%$ error in $\delta_{\rm ss}$ is here
already about $70$~kHz, $2\%$ of $\OR$, the scale factor $s$, $1.015$ in the
main data set, was calibrated in the gate itself. An error in $s$ tilts the dressed axis, and moves the conditional phase
measured from the target side and from the control side differently, while for
a diagonal gate the two must agree. We have thus set $s$ to the value at
which they agree. We then set the phase to $\pi$ by the offset of all cavity
tones from the dressed splitting, $-30$~kHz in the main data set, which moves $\Phi$ by about $\pi$ per $100$~kHz: the conditional phase is
measured with the Ramsey sequences of Appendix~\ref{app:fidelity} at a few
offsets, and the offset at which it crosses $\pi$ is taken. Since the dressed
splitting drifts, this offset has to be found again whenever the device is
recalibrated. It is important to note that since $s$
was chosen where the two sides agree, their agreement in the data,
$\Phi_t-\Phi_c=(-0.004\pm0.009)\pi$, is partly a result of the calibration.
The detuning of the control swap was scanned and kept at its design value, and
a scan of the delay between the rails placed it within $5$~ns, where its cost
is below $0.5\%$. The park--sideband field matching of
Appendix~\ref{app:fieldmatch} was not performed.

We took each data set in a single calibration state, with the mixers verified
before every block of measurements, and the transmon's coherence and the exchange rate of the target alone measured before and after. Any change of calibration
started a new data set, and different data sets are not pooled. A data set
taken the night before the main one, at the same settings, gave
$F_{\rm p}=0.726\pm0.005$. Three later data sets, with an amplifier added to the
target's drive chain, gave $0.67$ to $0.71$, and two at equal rates gave
$0.663\pm0.009$ and $0.695\pm0.005$. In order to separate the effect of the rates from a change of the device, we then alternated the settings of
the main data set with
those at equal rates within one calibration. The two gave $0.694\pm0.006$ and
$0.685\pm0.007$, equal within $0.009\pm0.009$, so that equal rates did not
change the fidelity by more than $0.03$. At this time the settings of the main data set gave
$0.037\pm0.008$ less than in the main data set. The
transmon's $T_2^E$ was $22.5$ and $25.8~\mu$s before and after, against
$27.1~\mu$s during the main data set, which accounts for up to $0.013$ in the model. The target's exchange
rate and the calibration of the mixers were unchanged, and the rest of the change is not identified.

Two properties of this device, beyond its coherence, limit the gate. First, the
target loses coherence in its exchange within a window of drive frequency and
amplitude near its sideband. At the displacement of the gate it appeared at
Rabi rates of $3.9$ to $4.2$~MHz, and we therefore operate at $3.6$~MHz, which
sets the exchange rate. Faster designs, which require a larger drive on the
target, encountered this loss and gave a lower fidelity than the played gate. Second,
the transmon showed slow periods, several minutes long, in which about $10\%$
of the shots start excited. Measurements taken in these periods were detected
by their own readout references and repeated, and the fidelity measured within
them differs by only $+0.002\pm0.018$.

\subsection{Measurement of the Process Fidelity}
\label{app:fidelity}

We quantify the gate by its process fidelity $F_{\rm p}$, also called the entanglement fidelity, to an ideal
CZ~\cite{Gilchrist2005}. For a gate that only adds phases to the basis states
$\ket{00}$, $\ket{01}$, $\ket{10}$ and $\ket{11}$, $F_{\rm p}$ depends on two
kinds of quantities. The first are the four return probabilities
$\mathcal{C}_{xx}$: the probability that the basis state $\ket{x}$ is found in
$\ket{x}$ after the gate. The second are the six coherences
$\mathcal{C}_{xy}$, $x\neq y$: the fraction of an equal superposition of
$\ket{x}$ and $\ket{y}$ whose coherence survives the gate, as a complex number
whose phase is the relative phase added by the gate. With
$\mathcal{C}_{yx}=\mathcal{C}_{xy}^*$, the process fidelity, with the single-qubit $Z$ rotations
fixed as in Eq.~\eqref{eq:fidelity}, is
\begin{equation}
  F_{\rm p} = \frac{1}{16}\sum_{x,y} s_x s_y\,\mathcal{C}_{xy},\qquad s=(1,1,1,-1).
\label{eq:Fpro}
\end{equation}
For an ideal CZ every $\mathcal{C}_{xy}$ has unit magnitude, and the
coherences between $\ket{11}$ and the other states carry the sign $-1$ of the
CZ, so that every term is $1/16$ and $F_{\rm p}=1$. The CZ enters Eq.~\eqref{eq:Fpro} through these signs. Since $\mathcal{C}_{xy}+\mathcal{C}_{yx}=2\,\mathrm{Re}\,\mathcal{C}_{xy}$, each coherence counts with its magnitude times the cosine of its phase, so that a conditional phase $\Phi=\pi+\delta$ reduces the coherences of $\ket{11}$ by $\cos\delta$, while a gate without conditional phase makes them count negatively. Scored against the identity instead, with $s=(1,1,1,1)$, the measured magnitudes of the main data set would give $F_{\rm p}\approx0.21$ instead of $0.73$. Transfers of population
between basis states do not enter $F_{\rm p}$ separately; they appear only as a
lower return probability.

All states are prepared and read through the ancilla. Each sequence starts by
locking the ancilla in $\ket{+}$ or $\ket{-}$, by a $\pi/2$ pulse followed by
the Rabi drive at a phase of $\pm\pi/2$. Both rails are then filled at their
parks, the excitation is swapped from the ancilla into the rails, the gate is
played, the excitation is swapped back, the rails are emptied, the Rabi drive
is ramped down, and a final $\pi/2$ pulse maps the dressed state onto the
readout axis. A jump of $\pi$ in the phase of the Rabi drive exchanges
$\ket{+}$ and $\ket{-}$, which selects whether a photon is loaded into a rail,
and a jump of $\pi/2$ loads an equal superposition. The ten independent
elements of $\mathcal{C}$ are measured in three ways.

The return probabilities are measured by loading a basis state, passing it
through the gate and unloading it. The excitation of the ancilla is then
compared with that of the same sequence without the gate.

The four single-rail coherences are measured by a Ramsey sequence. A
superposition is loaded into one rail, with the other rail in $\ket{0}$ or $\ket{1}$, and
  after unloading, the final phase jump is delayed by $0$, $64$, $128$ or
  $192$~ns, so that the four delays sample a Ramsey fringe at the dressed
  splitting. The ratio of the fringe amplitudes with and without the gate is
  the magnitude of the coherence, and the difference of the fringe phases is
  its phase. The conditional phase is the difference between this phase with
  the other rail in $\ket{1}$ and in $\ket{0}$, measured as $\Phi_t$ on the
  target and as $\Phi_c$ on the control.

The two coherences between states of both rails, $\ket{00}$ with $\ket{11}$ and
$\ket{01}$ with $\ket{10}$, are measured by loading superpositions into both
rails, and reading them through a half swap of the control. Alternating the
signs of the two loading jumps cancels the single-rail signal that appears at
the same fringe frequency.

Since every element is a ratio to the same sequence without the gate, the
preparation, the swaps, the fill and empty and the readout cancel, and
$F_{\rm p}$ describes the gate alone. It therefore does not include the fill
and empty, about $0.02$ in the model, nor photon loss in the partner rails,
absent on this device, about $0.03$ in the model.

The main data set consists of 31 repetitions of the full set of 35 sequences,
with 1200 shots per point. The statistical error of $F_{\rm p}$ combines the
errors of all ten elements, each increased by a factor of 1.75 to account for
the scatter between repetitions beyond their statistical errors. Run on the model, the protocol reads $F_{\rm p}$ high by
$0.008$ at the played gate, and by up to $0.03$ for deliberately
miscalibrated gates, which is the systematic error we quote. A readout error could lower $F_{\rm p}$ by
up to a further $0.02$. The protocol also reads $\Phi_t$ high by up to
$0.16\pi$, while $\Phi_c$ is read within $0.02\pi$, so $\Phi_c$ is the more
reliable of the two phases. Optimizing the two single-qubit $Z$ rotations instead of
fixing them gives $F_{\rm p}=0.733$, and replacing the measured $\mathcal{C}$
by the closest matrix that describes a physical process leaves $0.730$. The corresponding average gate
fidelity~\cite{Nielsen2002} is $0.76$ to $0.78$, depending on the leakage out
of the basis states, which we do not measure.

Comparing with the model, read through the same protocol, we can see that the
measured gate differs almost only in the three coherences between $\ket{00}$ and the other
states, which are $11.5\pm1.8\%$ lower than predicted. The error sources we
could model at their measured sizes, namely residual excitation of the
ancilla, thermal photons in the rails, and miscalibration of the exchange rates
and of the Stark-shift cancellation, together account for $0.01$ to $0.02$ in
$F_{\rm p}$, and do not reproduce this pattern. Heralding the initial state of
the ancilla additionally excluded its residual excitation. The origin of this loss is not identified.

\newpage
\bibliography{main}

\end{document}